\documentclass[10pt,letterpaper]{article}
\usepackage[utf8]{inputenc}

\usepackage{graphicx} 

\usepackage{kashsty}
\usepackage{kashdef}
\usepackage{kashThm}

\usepackage{algorithm}
\usepackage{algorithmic}

\usepackage{array}
\usepackage{multirow}
\usepackage{booktabs}

\usepackage{bbm}
\usepackage[round,authoryear]{natbib}

\usepackage{tikz}
\usetikzlibrary{calc,fit,backgrounds,positioning,shapes,arrows}
\usetikzlibrary{bayesnet}

\usepackage{longtable}

\usepackage{colortbl}

\usepackage[margin=1.27in]{geometry}

\title{Shared State Hierarchical Hidden Markov Mixtures
for Clustering Full Opera Audio Data}
\author{Adam B Kashlak\\
\large
Mathematical and Statistical Sciences\\
\large
University of Alberta, Edmonton, Canada
}

\begin{document}

\maketitle

\begin{abstract}
  Methodology for the clustering of complex audio data 
  from human speech to animal sounds to musical compositions 
  has garnered much past research.  This especially holds true within
  the framework of Bayesian hierarchical models.  Nevertheless,
  clustering full musical compositions such as entire operas of
  audio data while adapting to 
  composers, recording artifacts, and the ordered sequence that  
  musical pieces are performed lacks its own methodology.  This work proposes
  a mixture of hierarchical hidden Markov models designed to 
  cluster at three levels simultaneously being, from highest
  to lowest, a mixture model of full operas composed of a piece-sequence
  modeled by an HMM where each piece is a sequence of clips 
  modeled by a Topological HMM  for functional data time series.
  This approach is designed to share information across operas where
  operas share the same piece types (e.g. instrumental, duet) 
  and the same clip states corresponding to the instruments and 
  vocal sounds present in each piece.  This shared information 
  allows for stronger fits to massive datasets.
  The shared state hidden Markov mixture
  is shown to be stable, able to recover parameters and latent 
  variables, and efficiently fit to data via 
  a structured variational inference 
  algorithm.  As a motivating idea, we cluster
  a self-constructed dataset comprised of 60 operas, 2317 individual
  pieces of music, split into 1,075,921 clips being log power spectral
  densities treated as random elements from an appropriately 
  chosen Gaussian measure.
\end{abstract}

\section{Introduction}

The paradigm of Bayesian hierarchical models and general
latent variable models 
has had a 
profound effect and countless uses across a variety of 
areas of statistical analysis especially since the advent
of powerful enough computers and clever enough algorithms 
to fit such 
models to large complex datasets.  The field of clustering,
mixture models, and latent states are no exception to this
fact with such models as the
Besag–York–Mollié model \citep{BESAG1991},
Latent Dirichlet Allocation \citep{BLEI2003}, 
Latent Block Models \citep{GOVAERT2010},
Bayesian additive regression trees \citep{chipmanBART2010},
and more.  One critical feature of some of these 
models is the ability to share statistical 
information across groups in order to improve overall
model performance.  In line with that, we propose our
so-called \textit{Shared State Hierarchical Hidden Markov Mixture}
(SSHHMM),
which is an independent mixture of hierarchical hidden Markov
models where the latent states are shared across the entire
dataset to strengthen model performance.

There is a large volume of related work concerning both 
hierarchical mixture models and mixtures of hidden Markov
models (HMMs).
The setting of these models concerns $M$ datasets who are
each generated from one of $K$ mixture models, HMMs, or 
otherwise with one methodological goal being to cluster
the datasets based on which of the $K$ models generated
each of them.
The original hierarchical HMM was proposed in 
\cite{FINE1998}.
Other literature on hierarchical mixture models includes
\cite{VASCONCELOS1998,COLOMBI2025}, and
literature on HMM-mixtures includes
\cite{SMYTH1996,COVIELLO2014} among many others.
There are also past works that  considered mixture
modeling with a shared collection of parameters
\citep{TEH2004,TEH2006,SORIANO2019}.

In contrast, we do not assume this setting of independent 
unlabeled instances from a candidate set of HMMs.  
Instead, we assume there exists a larger shared 
candidate pool of hidden states for both levels of a 
hierarchical HMM and each dataset is generated
from some mixture of those HHMMs.  
The mathematical framework of this data generation mechanism 
is outlined in Section~\ref{sec:dataModel}.
As the motivating example, 
let our dataset consist of $M$ full operas.  Each opera 
consists of $N_m$ tracks or pieces of music.  These pieces
each have their own latent state such as instrumental, duet, or 
chorus among others.  Each piece of music furthermore is an 
audio waveform $X_{m,n}(\tau)$ that is a function of time $\tau$,
which can be split into $t=1,\ldots,T_{m,n}$ clips.
The overall framework of this method is to assume a 
functional data or so-called Topological HMM \citep{KASHLAK_THMM} 
for each of the pieces of music $X_{m,n,t}(\tau)$ across
the clips $t= 1,\ldots,T_{m,n}$ for each choice of  
$m\in\{1,\ldots,M\}$
and $n\in\{1,\ldots,N_m\}$.  Here, we assume that the 
emission distributions are shared among the pieces of music;
i.e. each is comprised of similar instruments and vocal ranges.  
The sequences of pieces of music for each opera 
being $X_{m,1},\ldots,X_{m,N_m}$ are assumed to follow
their own HMM whose hidden state dictates the transition probabilities
for each piece of music; e.g. arias sound different than ensembles,
and most operas begin with an instrument-only overture.
At the highest level, the $M$ operas are clustered as a mixture 
model which dictates the transition probabilities between 
each piece of music; e.g. the uninterrupted flow of Wagner 
versus the more discretely separately musical pieces of Verdi.
While only the work of \cite{KASHLAK_THMM} is used at the clip
level for functional data clustering, many other approaches
to functional data clustering exist in the literature
\citep{JACQUES2014}.

Our proposed model for clustering operas is spiritually 
similar to the famous and well-regarded 
Latent Dirichlet Allocation (LDA) developed
for document clustering \citep{BLEI2003,HOFFMAN2010}.
LDA takes a corpus of documents (e.g. articles in a newspaper)
and decomposes them into a so-called \textit{bag of words}
model where each word has latent \textit{topics} associated
with it.  Their model is based on discrete counts and 
exchangeable components; that is, word order and document
order are not taken into account.  In contrast, we take a functional
data approach at the lowest (clip) level rather than a word
count, and we impose two levels of HMM rather than considering
the data as unordered.  Moreover, LDA is a topic-model meaning
that each document and word is a mixture of topics whereas
our SSHHMM provides hard clustering of the operas.  
This is discussed more 
in Section~\ref{sec:musicClust} where the opera dataset
we constructed is fit by the SSHHMM, LDA, and the latent
block model of \cite{GOVAERT2010}.  See Section~\ref{sec:relatedModels}
for a brief comparison of these three models.

The extension of LDA to ordered, specifically Markovian,
data was addressed in \cite{GRUBER2007}, which replaces the
LDA ``bag-of-words'' model with a Markov chain.  
There also has been much work on the analysis and 
clustering of music data 
\citep{QI2007,TURNBULL2008,REN2010} as well as other
statistical learning methods for music clustering
\citep{logan2000,mandel2005,kim2006}.
While we borrow some of the ideas from these works
such as mean centering of the log spectra, our
motivating problem of clustering entire operas appears
to have not been considered in the academic literature
up until now.

In this work, the SSHHMM is fit to data making use of 
a variational inference algorithm taking inspiration
from past works using such approaches on Bayesian 
hierarchical models \citep{GOVAERT2010,HOFFMAN2010,HOFFMAN2013}.
In line with that, 
we make use of the so-called stick-breaking
representation of the Dirichlet process and the 
\textit{GEM} distribution attributed to 
the PhD thesis of 
\cite{MCCLOSKEY1965},
the short note of \cite{ENGEN1975},
and unpublished notes of
Griffiths (circa 1980) all working in statistical ecology.
The {GEM} distribution appears to have been first
christened so in Section 13 of \cite{EWENS1990}.
A modern work on such stick-breaking processes is 
\cite{RODRIGUEZ2010}.
The proposed SSHHMM model is detailed in Section~\ref{sec:dataModel}
and the fitting algorithm based on structured variational
inference is explained in Section~\ref{sec:modelFit}.
A comprehensive list of notation useful for the readers
and author for navigating the 
SSHHMM model and its variational fitting algorithm 
can be found in Table~\ref{tab:notation} in 
Appendix~\ref{app:notation}.

For data analysis, some extensive simulation experiments are
detailed in Section~\ref{sec:simulation}.
The actual opera data is outlined and clustering results are
presented in Section~\ref{sec:musicClust} with the 
complete listing of the recordings in the dataset, that we constructed 
ourselves, detailed in Table~\ref{tab:operaList} in 
Appendix~\ref{app:notation}.
The dataset with post-processed wav files parsed and transformed 
via Welch's power spectral density is available with 
associated R and C code at 
\url{https://github.com/cachelack/Musical-Markov-Models.git}.
The idea of clustering music with the THMM of 
\cite{KASHLAK_THMM} stemmed from some investigations
into fitting this model to single pieces of music.
Such a toy example of fitting a THMM to the ragtime staple
``Ballin' the Jack'' can be found in Appendix 
\ref{app:dixie}.  

\subsection{Related Models}
\label{sec:relatedModels}

To our knowledge, there is no model that targets the
exact same structure as our proposed SSHHMM.
Nevertheless, there are strong similarities 
with two well established statistical models:
Latent Dirichlet Allocation and 
Latent Block Models.  These are briefly
described below in contrast to our SSHHMM
and empirically compared to the SSHHMM
on our opera dataset in Section~\ref{sec:musicClust}.
Table~\ref{tab:tripleComp} briefly compares the three methods.

Both of these related models are based on counts 
data.  To apply them to our opera data, 
we map the opera clips into a codebook and 
count occurrences
to create a sparse matrix of counts as discussed in 
Section~\ref{sec:musicClust}.
To summarize the main finding of this triple 
comparison,
learning clip states jointly by sharing information
across all operas and levels as the SSHHMM does
results in more stable clustering than constructing
a clip-level codebook and proceeding with counts data.
Furthermore, the latent piece-types we derive  
match musical categories and are stable across multiple
refits of the SSHHMM model.

\begin{table}[]
    \centering
    \begin{tabular}{rccccc}
      \hline\hline
         & row (operas) & col (clips) & label assign
         & ordering & observations \\
         \hline
         SSHHMM & hard class & latent state & clip, piece, opera  
                & Markov & functional\\
         LDA    & topics & topics & each word & exchangeable 
                & counts \\
         LBM    & hard class & hard class & each entry & none &
                counts \\
         \hline\hline
    \end{tabular}
    \caption{A quick comparison of SSHHMM versus 
    Latent Dirichlet Allocation (LDA) and 
    the Latent Block Model (LBM).}
    \label{tab:tripleComp}
\end{table}

\subsubsection*{Latent Dirichlet Allocation}

Latent Dirichlet Allocation (LDA) is the invention of 
\cite{BLEI2003} designed as a hierarchical Bayesian
approach to topic modeling in a corpus of documents.
In brief, for a given corpus (e.g. a newspaper), there
is a collection of documents (e.g. newspaper articles),
and these documents are all comprised of words.  
Each word has associated with it some hidden topics;
for example, ``bill'' may come from the \textit{politics}
topic, ``ball'' from the \textit{sports} topic, and
``pass'' could come from either \textit{politics} or
\textit{sports} depending on if we are passing a 
bill or a ball. Of note, LDA treats a document as a
bag-of-words meaning that the order in which the 
words occur is not considered within the model.
Ultimately, each document is identified as a mixture
of these latent topics.

Computationally, 
we make use of the 
variational approach to LDA outlined in 
\cite{HOFFMAN2010}.
However, a direct comparison of the output is not 
immediately possible as a critical difference 
between LDA and our proposed SSHHMM is that LDA 
is a topic model whereas our SSHHMM is a mixture 
model.  That is, LDA will identify documents (operas)
as a combination of topics whereas SSHHMM assigns
a hard cluster label to each opera.  To extract
a cluster from LDA, we apply k-means to the 
topics proportions. 
In a separate test, 
we also consider LDA's ``documents'' to be 
individual pieces instead of just full operas.

\subsubsection*{Latent Block Model}

The Latent Block Model (LBM) is a co-clustering 
method, which, abstractly speaking, takes data in 
a rectangular matrix and simultaneously clusters
the rows and columns.  Specifically, this is the 
contingency table LBM of \cite{GOVAERT2010}.
One important assumption of this model is that
the rows and columns are independent draws.

In our setting, we use the same codeword 
representation of the opera clips as considered
by LDA.  Then, 
our contingency table to co-cluster  has 
one row for each opera, one column for each
codeword, and a count of how many times a certain
codeword appears in a certain opera.
In similar style to SSHHMM and LDA, we
fit this model via a variational EM algorithm with a 
factorised posterior over row and column clusters.

\section{Shared State HHMMs}
\label{sec:SSHHMM}

\subsection{Data Generation Mechanism}
\label{sec:dataModel}

Let $X_1,\ldots,X_M$ denote $M$ operas, where opera $m$ is an ordered
sequence $X_{m,1},\ldots,X_{m,N_m}$ of $N_m$ pieces of music.
Piece $n$ of opera $m$ is in turn split into $T_{m,n}$ short clips of
audio, say, 0.5 seconds in length.  
We write $X_{m,n,t}$ for the log power spectral density of
clip $t$, regarded as a random element of a separable Banach space
$\mathcal{X}$ of functions on $[0,1]$. Thus, each
$X_{m,n} = (X_{m,n,1},\ldots,X_{m,n,T_{m,n}})$ is a functional time
series.  The model has three levels of latent variables
(hidden states or cluster labels)
ordered from the lowest level to the highest level:
\begin{enumerate}
  \renewcommand{\theenumi}{\Roman{enumi}} 
  \renewcommand{\labelenumi}{\theenumi.}
  \item a \emph{clip state} $\mathcal{S}_{m,n,t}\in\{1,\ldots,S\}$ for
        each clip.
  \item a \emph{piece type} $\mathcal{P}_{m,n}\in\{1,2,\ldots\}$ for
        each piece with the convention $\mathcal{P}_{m,0}=0$ for a
        fixed start state;
  \item an \emph{opera cluster} $\mathcal{O}_m\in\{1,2,\ldots\}$ for
        each opera;
\end{enumerate}
The clip states and their emission distributions are shared by all
pieces, the piece types are shared by all operas, and operas in the
same cluster share the Markov transition probabilities 
between piece types.
This sharing across observations reinforces the statistical 
information and makes fitting such models tractable.  
In what follows, the hyperparameters $\gamma,\alpha_0,\eta>0$ and
$\lambda_s\in \real_+^S$ for $s=0,\ldots,S$, and the dimension $d$,
are all taken as fixed.

For the clip level (I), we model the sequence of clips within
a piece as a 
Topological Hidden Markov Model (THMM) 
using the formulation from \cite{KASHLAK_THMM}.
Let $\mu$ be a centred Gaussian measure on $\mathcal{X}$ with
Cameron--Martin space $\mathcal{H}_\mu$; for example, Wiener measure
on $C_0[0,1]$, for which
$\mathcal{H}_\mu = W^{2,1}_0[0,1] = \{h : h(0)=0,\ h'\in L^2[0,1]\}$.
Each clip state $s$ has a mean shift $h_s\in\mathcal{H}_\mu$ and
emission measure $\mu_s = \mu(\,\cdot\,-h_s)$.
A draw from $\mu$ lies outside $\mathcal{H}_\mu$ almost surely, so 
the shifts $h_s$, but not the emissions, are
required to lie in the Cameron--Martin space.  By the Cameron--Martin
theorem, the $\mu_s$ are
mutually equivalent Gaussian measures with likelihood ratio
$$
  \ell_s(x) = \frac{d\mu_s}{d\mu}(x)
  = \exp\left\{ \widehat{h}_s(x) - \frac{1}{2}\|h_s\|_{\mathcal{H}_\mu}^2 \right\},
$$
where $\widehat{h}_s$ is the Paley--Wiener integral of $h_s$;
that is, $\widehat{h}_s\in\mathcal{X}^*_\mu$, the closure
of the dual space $\mathcal{X}^*$ embedded into $L^2(\mu)$, 
such that $h_s = R_\mu(\widehat{h}_s)$ where $R_\mu$ is
the covariance operator of $\mu$; see Section 2.4 
of \cite{BOGACHEV1998}.
If at least
one $h_s\notin\mathcal{H}_\mu$, the corresponding states would be
mutually singular measures and the likelihood below would not exist.  
Hence, the choice of Cameron-Martin 
space has a strong effect on the final fitted model;
see \cite{KASHLAK_THMM} for some examples.  In this work, 
we mainly work with $W_0^{2,1}[0,1]$ and the corresponding Wiener 
measure, but could consider others within this framework.

Conditional on its piece type $\mathcal{P}_{m,n}=p$, the piece
$X_{m,n}$ is a THMM with initial distribution
$\sigma_p$ and transition matrix $B_p$ on the clip states:
$$
  \mathcal{S}_{m,n,1} \dist \sigma_p,
  \qquad
  \mathcal{S}_{m,n,t}\,|\,\{\mathcal{S}_{m,n,t-1}=s\} \dist B_p(s,\cdot),
  \qquad
  X_{m,n,t}\,|\,\{\mathcal{S}_{m,n,t}=s\} \dist \mu_s .
$$
Let $\phi_p = (\sigma_p,B_p)\in\Phi$ be 
the parameters that distinguish piece type dynamics where
$\Phi = \Delta^{S-1}\times(\Delta^{S-1})^{S}$ and 
$\Delta^{S-1}$ is the probability simplex in $\real^S$.  
Summing over all clip state sequences results in 
a piece $x=(x_1,\ldots,x_T)$ of type $p$ that has density
\begin{equation}
  \label{eqn:pieceLik}
  f(x\,|\,\phi_p) =
  \sum_{s_1,\ldots,s_T=1}^{S}
  \sigma_p(s_1)\,\ell_{s_1}(x_1)
  \prod_{t=2}^{T} B_p(s_{t-1},s_t)\,\ell_{s_t}(x_t)
\end{equation}
with respect to $\mu^{\otimes T}$, which is computed by the forward
algorithm (alpha pass) from the Baum-Welch algorithm
\citep{BAUM1966,BAUM1970,FERGUSON1980,RABINER1989}.  
Hence, an instrumental piece and an ensemble are built from the same
clip-level sounds but move between them differently.

For the piece level (II), we model the sequence of pieces 
as a Hierarchical Dirichlet Process Hidden Markov Model (HDP-HMM).
In particular, we use the HDP formulation
\citep{TEH2004,TEH2006} of the infinite hidden Markov model
\citep{BEAL2001}, in which the emission of a hidden state is an entire
piece with density \eqref{eqn:pieceLik}.  
As well, the (sticky) HDP-HMM has been
applied to audio data in \cite{FOX2011} for speaker diarization.
Accordingly, the base
measure $H$ is a distribution on the THMM parameters $\Phi$ 
and not on the choice of 
function space $\mathcal{X}$.  We take the product of Dirichlet
distributions
$$
  H = \text{Dir}(\lambda_0)\otimes\bigotimes_{s=1}^{S}\text{Dir}(\lambda_s),
$$
where the first factor is the law of $\sigma_p$ and factor $s$ is the
law of row $s$ of $B_p$.
The global measure $G_0\dist\distDProc{\gamma}{H}$ has a
stick-breaking representation as is common in the Dirichlet
process literature,
$$
  G_0 = \sum_{p=1}^\infty \beta_p\delta_{\phi_p},~\text{ with }
  \phi_p\distiid H~\text{ and }~\beta\dist\text{GEM}(\gamma),
$$
where $\beta\dist\text{GEM}(\gamma)$ is constructively
defined as
$$
  \beta_p' \distiid \distBeta{1}{\gamma}
  ~~\Rightarrow~~
  \beta_p = \beta'_p\prod_{l=1}^{p-1}(1-\beta_l').
$$
The atoms $\phi_1,\phi_2,\ldots$ are the piece types, and they are
almost surely distinct because $H$ is non-atomic.

For each opera cluster $o=1,2,\ldots$ and each previous piece type
$k=0,1,2,\ldots$, we draw a transition measure
$$
  G_o^{(k)} \,|\, G_0 \distiid \distDProc{\alpha_0}{G_0},
  \qquad
  G_o^{(k)} = \sum_{p=1}^\infty \pi_{o,p}^{(k)}\delta_{\phi_p} .
$$
Since $G_0$ is discrete, every $G_o^{(k)}$ is supported on the same
atoms, so the weights
$\pi_o^{(k)} = (\pi_{o,1}^{(k)},\pi_{o,2}^{(k)},\ldots)$ are indexed
by the global piece types and satisfy
$\pi_o^{(k)}\,|\,\beta\distiid\distDProc{\alpha_0}{\beta}$
\citep{TEH2006}. The explicit GEM construction is
$$
  \pi_{o,p}^{(k)\prime}\,|\,\beta \dist
  \distBeta{\alpha_0\beta_p}{\alpha_0\Bigl(1-\sum_{l=1}^{p}\beta_l\Bigr)}
  ~~\Rightarrow~~
  \pi_{o,p}^{(k)} = \pi_{o,p}^{(k)\prime}\prod_{l=1}^{p-1}\bigl(1-\pi_{o,l}^{(k)\prime}\bigr).
$$
The vector $\pi_o^{(k)}$ is row $k$ of the cluster-$o$ transition
matrix $A^{(o)}$ between piece types, and $\pi_o^{(0)}$ is its initial
distribution.  For an opera in cluster $\mathcal{O}_m=o$,
$$
  \mathcal{P}_{m,n}\,|\,\{\mathcal{P}_{m,n-1}=k,\,\mathcal{O}_m=o\}
  \dist \pi_o^{(k)},
  \qquad
  X_{m,n}\,|\,\{\mathcal{P}_{m,n}=p\} \dist f(\,\cdot\,|\,\phi_p),
$$
for $n=1,\ldots,N_m$, where the pieces of an opera are conditionally
independent given their types.

\begin{figure}[t]
    \centering
    \begin{tikzpicture}

        \node[latent] (beta) at (0,5.2) {$\beta$};
        \node[const]  (gam)  at (-1.9,5.2) {$\gamma$};

        \node[latent] (pi)   at (0,3.1) {$\pi_o^{(k)}$};
        \node[const]  (alf)  at (-1.9,3.1) {$\alpha_0$};

        \node[latent] (omega) at (-5.0,3.1) {$\omega$};
        \node[const]  (eta)   at (-5.0,4.6) {$\eta$};

        \node[latent] (O)  at (-5.0,0) {$\mathcal{O}_m$};
        \node[latent] (p1) at (-2.4,0) {$\mathcal{P}_{m,1}$};
        \node[latent] (p2) at (0,0)    {$\mathcal{P}_{m,2}$};
        \node[const]  (dots1) at (1.8,0) {$\cdots$};
        \node[latent] (pn) at (3.6,0)  {$\mathcal{P}_{m,N_m}$};

        \node[obs] (X1) at (-2.4,-2.8) {$X_{m,1}$};
        \node[obs] (X2) at (0,-2.8)    {$X_{m,2}$};
        \node[const] (dots2) at (1.8,-2.8) {$\cdots$};
        \node[obs] (Xn) at (3.6,-2.8)  {$X_{m,N_m}$};

        \node[latent] (phi) at (0,-5.6) {$\phi_p$};
        \node[const]  (H)   at (-1.9,-5.6) {$H$};

        \coordinate (cTrans) at (2.5,3.75);
        \node[draw, rectangle, rounded corners, inner sep=7pt,
              fit=(pi)(cTrans)] (plate_trans) {};
        \node[anchor=north east, font=\footnotesize] at (plate_trans.north east)
             {$o\ge1,\ k\ge0$};

        \coordinate (cOpera) at (5.0,-3.9);
        \node[draw, rectangle, rounded corners, inner sep=7pt,
              fit=(O)(p1)(pn)(X1)(Xn)(cOpera)] (plate_opera) {};
        \node[anchor=south east, font=\footnotesize] at (plate_opera.south east)
             {$m = 1, \dots, M$};

        \coordinate (cType) at (1.3,-6.2);
        \node[draw, rectangle, rounded corners, inner sep=7pt,
              fit=(phi)(cType)] (plate_type) {};
        \node[anchor=south east, font=\footnotesize] at (plate_type.south east)
             {$p\ge1$};

        \edge {gam} {beta};
        \edge {beta, alf} {pi};
        \edge {eta} {omega};
        \edge {omega} {O};
        \edge {H} {phi};

        \edge {p1} {p2};
        \edge {p2} {dots1};
        \edge {dots1} {pn};

        \edge {pi} {p1, p2, pn};
        \edge {O} {p1};
        \draw[->, >={triangle 45}] (O) to[bend right=30] (p2);
        \draw[->, >={triangle 45}] (O) to[bend right=24] (pn);

        \edge {p1} {X1};
        \edge {p2} {X2};
        \edge {pn} {Xn};
        \edge {phi} {X1, X2, Xn};

    \end{tikzpicture}
    \caption{A graphical model for the shared-state hierarchical hidden
    Markov mixture.  Shaded nodes are observed data.  
    Each $X_{m,n}$ is an
    entire piece of music with the clip-level THMM marginalised out
    of the diagram as
    in \eqref{eqn:pieceLik}; i.e. 
    the clip states and the shared emission
    measures $\mu_1,\ldots,\mu_S$ are not shown here.  
    The first piece type
    $\mathcal{P}_{m,1}$ is drawn from the starting 
    row $\pi_o^{(0)}$ of $A^{(o)}$.}
    \label{fig:graphModel}
\end{figure}
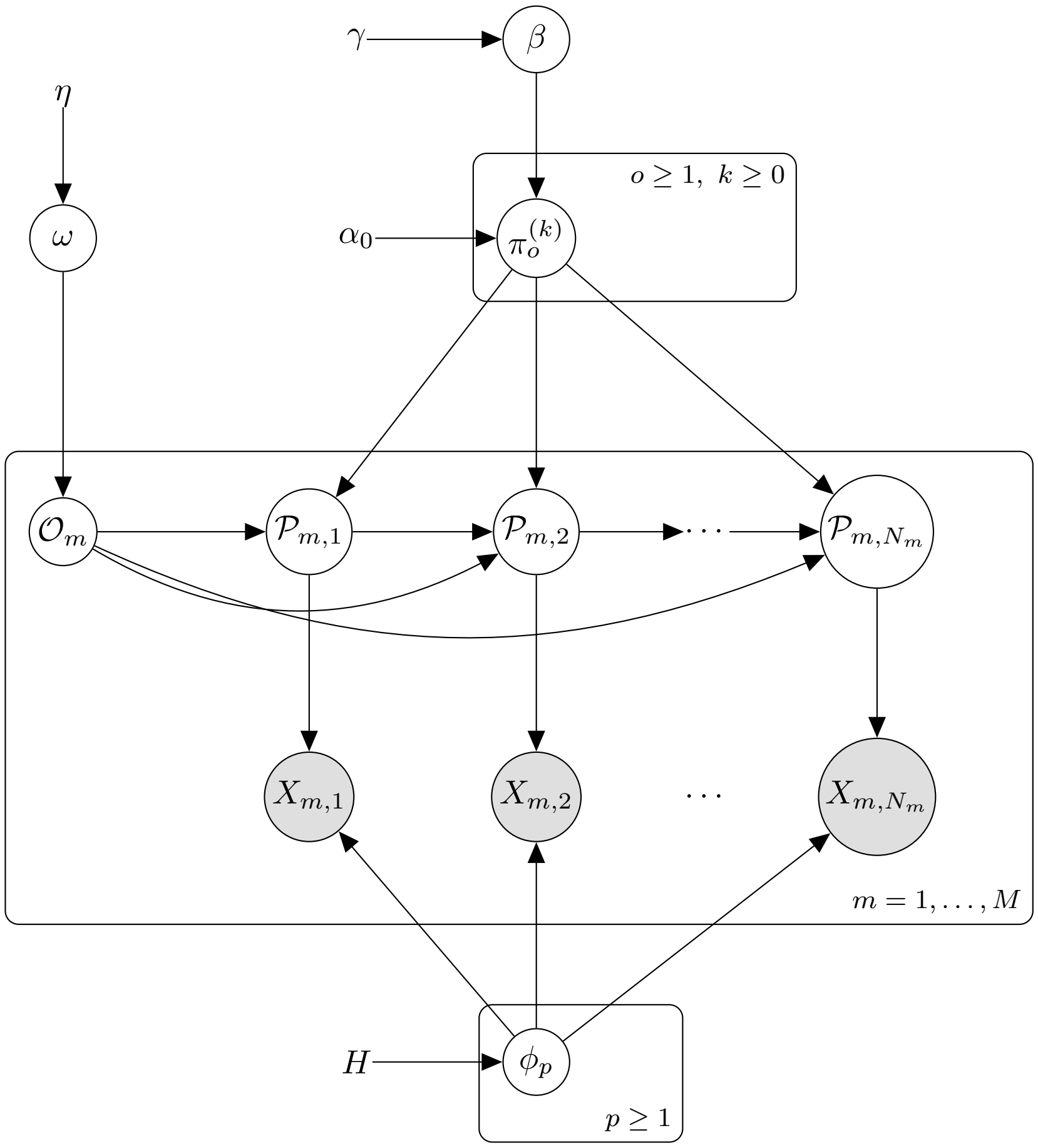

For the opera level (III), we model the
opera clusters as a Dirichlet process mixture,
$$
  \omega\dist\text{GEM}(\eta),
  \qquad
  \mathcal{O}_m\,|\,\omega \distiid \omega,
  \quad m=1,\ldots,M,
$$
where the operas are conditionally independent given their cluster
labels and the global parameters.  
Two operas in the same cluster thus
share the entire transition probability family 
$\{\pi_o^{(k)}\}_{k\ge0}$, and so the same
propensities for one type of piece to follow another. 
All clusters draw on the same piece types 
$\{\phi_p\}$ through $\beta$.
The complete model is depicted in Figure~\ref{fig:graphModel}.

\begin{remark}[The starting state: Overture]
Specific to our motivating problem of clustering operas, 
most of the 60 operas in our dataset begin with the hidden 
piece-state \textit{overture} being a full orchestral 
ensemble with no vocal accompaniment.
However, 
the hidden states of a nonparametric model are unlabeled, so a
particular state cannot be a priori declared to be the overture.  
Instead, the starting row $\pi_o^{(0)}$ 
concentrates on whichever piece types open the operas of cluster $o$,
and these can be interpreted after model fitting.
Based on our manual labeling below, almost all of the 
pure-instrumental pieces are assigned to the same hidden
state by the SSHHMM.
\end{remark}

\begin{remark}[Sethuraman's representation]
For the sake of online variational inference, the work of 
\cite{WANG2011} represents each lower-level measure by its own
stick-breaking weights and atoms drawn from $G_0$ 
\citep{SETHURAMAN1994}.
In our setting, this would be 
$\tilde\pi_o^{(k)}\dist\text{GEM}(\alpha_0)$ and
$c_{o,j}^{(k)}\,|\,\beta\distiid\beta$ for $j=1,2,\ldots$, with
$G_o^{(k)} = \sum_{j}\tilde\pi_{o,j}^{(k)}\delta_{\phi_{c_{o,j}^{(k)}}}$.
The weights $\tilde\pi_{o}^{(k)}$ are indexed by local sticks, several
of which may point to the same piece type.  Hence, 
they are not themselves
transition probabilities.  The two representations are linked by
$$
  \pi_{o,p}^{(k)} = \sum_{j=1}^\infty \tilde\pi_{o,j}^{(k)}\,
  \mathbbm{1}\bigl\{c_{o,j}^{(k)}=p\bigr\},
$$
and $\pi_o^{(k)}$ determines the next row of $A^{(o)}$ to
be used by the Markov chain.
\end{remark}

\subsection{Model Fitting}
\label{sec:modelFit}

The model of Section~\ref{sec:dataModel} is fit by structured
variational inference; see \cite{BLEI2017} and the references
therein.  
That is, unlike the mean-field approach where all variables are 
treated as independent and product probabilities are used, we
maintain the \textit{structure} of Markov chain dependencies
among the latent variables.  We do, however, factor the 
variational distribution between 
latent states and the unknown parameters.  Thus, path and 
parameter uncertainty is decoupled to make model fitting 
tractable.  Furthermore, model parameters are treated as 
independent.

The posterior is approximated by a
distribution that factorises between the \emph{global} variables,
model parameters,
$\Theta_G = (\beta,\omega,\pi,\phi,h,\veps)$ and 
the \emph{local} variables, latent states specific to each opera,
$\Theta_{L,m} = 
(\mathcal{O}_m,\mathcal{P}_{m,\cdot},\mathcal{S}_{m,\cdot,\cdot})$, 
but is otherwise unrestricted on the local variables. 
This way
the dependence within each hidden chain and between the three
levels is preserved.  In particular, 
this is the approach of \cite{BEAL2003} for a
single HMM and of \cite{JOHNSON2014} for the HDP-HMM
as opposed to
the fully factorised scheme of \cite{WANG2011}.

The emission measures $\mu_s$ of Section~\ref{sec:dataModel} are
mutually equivalent by construction, 
but a clip drawn from any of them lies outside
$\mathcal{H}_\mu$ almost surely, so that the norm appearing in the
emission function of \cite{KASHLAK_THMM} is infinite for the raw data.
To avoid this, our model is therefore fit to a 
smoothed variant of each clip.  We also make use of a noise scale
$\varepsilon>0$, replacing $\mu$ by the law $\mu^{\varepsilon}$ of
$\varepsilon W$ for $W\dist\mu$, and $\mu_s$ by
$\mu^{\varepsilon}(\,\cdot\,-h_s)$. The previous
Section~\ref{sec:dataModel} is the case $\varepsilon=1$.  
Let $e_1,e_2,\ldots$ be an orthonormal basis of
$\mathcal{H}_\mu$ with each $e_i\in R_\mu(\mathcal{X}^*)$, so that each
$\widehat{e}_i$ is a continuous linear functional on $\mathcal{X}$.
Fix a dimension $d$, and set
$$
  Y_{m,n,t} =
  \bigl(\widehat{e}_1(X_{m,n,t}),\ldots,\widehat{e}_d(X_{m,n,t})\bigr)
  \in\real^d,
  \qquad
  \theta_s =
  \bigl(\langle h_s,e_1\rangle_{\mathcal{H}_\mu},\ldots,
        \langle h_s,e_d\rangle_{\mathcal{H}_\mu}\bigr)
  \in\real^d .
$$
Under $\mu^{\varepsilon}$ the functionals $\widehat{e}_1,\widehat{e}_2,\ldots$
are independent $\mathcal{N}(0,\varepsilon^2)$ random variables, and
so, exactly,
\begin{equation}
  \label{eqn:workModel}
  Y_{m,n,t}\,|\,\{\mathcal{S}_{m,n,t}=s\}
  \dist \mathcal{N}\bigl(\theta_s,\varepsilon^2I_d\bigr),
  \qquad
  g_s(y) = (2\pi\varepsilon^2)^{-d/2}
  \exp\left\{-\frac{1}{2\varepsilon^2}\,|y-\theta_s|^2\right\},
\end{equation}
where $g_s$ is a density with respect to Lebesgue measure on $\real^d$
and $|\cdot|$ is the Euclidean norm.  We refer to
\eqref{eqn:workModel}, together with the piece and opera levels of
Section~\ref{sec:dataModel} as the \emph{projected model}.
It is the model of Section~\ref{sec:dataModel} observed through the
first $d$ coordinates of each clip, and in it $g_s(Y_{m,n,t})$ takes
the place of $\ell_s(X_{m,n,t})$ in \eqref{eqn:pieceLik} and in
everything that follows.  The components of $h_s$ orthogonal to
$e_1,\ldots,e_d$ do not enter the projected model, and we take $h_s$ to
lie in the span of $e_1,\ldots,e_d$.

The projected model is the THMM of \cite{KASHLAK_THMM} applied to
smoothed clips.  Indeed, write
$X^{(d)}_{m,n,t}=\sum_{i=1}^{d}\widehat{e}_i(X_{m,n,t})\,e_i\in\mathcal{H}_\mu$
for the projection of a clip.  Then
$|Y_{m,n,t}-\theta_s|=\|X^{(d)}_{m,n,t}-h_s\|_{\mathcal{H}_\mu}$, and
\begin{equation}
  \label{eqn:OMvsRN}
  g_s(Y_{m,n,t}) = (2\pi\varepsilon^2)^{-d/2}\,
  b_s\bigl(X^{(d)}_{m,n,t}\bigr)^{1/\varepsilon^2},
  \qquad
  b_s(x) = \exp\left\{-\frac{1}{2}\|x-h_s\|_{\mathcal{H}_\mu}^2\right\},
\end{equation}
where $b_s$ is the emission function of the THMM obtained from the
Onsager--Machlup functional.  For $x\in\mathcal{H}_\mu$ this factorises
as $b_s(x)=\exp\{-\frac{1}{2}\|x\|_{\mathcal{H}_\mu}^2\}
\exp\{\langle h_s,x\rangle_{\mathcal{H}_\mu}-\frac{1}{2}\|h_s\|_{\mathcal{H}_\mu}^2\}$,
in which the first factor does not depend on the state and the second
has the form of the Cameron--Martin density $\ell_s$.  The
Onsager--Machlup functional thus yields, on the projected clips, the
same posterior state probabilities as a usual likelihood.  In
contrast to the infinite dimensional model, where no nontrivial analogue of
Lebesgue measure exists, the posterior distribution and the objective
function \eqref{eqn:elbo} of the projected model are defined with
respect to Lebesgue measure on $\real^d$, and \eqref{eqn:elbo} is a
lower bound on the logarithm of the marginal density of the projected
clips.
 
For Wiener measure on $C_0[0,1]$, 
the Gaussian measure corresponding to the Sobolev space
$W_0^{2,1}[0,1]$ used in the subsequent data analysis,
one may take
$$
  e_i(\tau) = \frac{\sqrt{2}\sin\bigl((i-\frac{1}{2})\pi\tau\bigr)}
                   {(i-\frac{1}{2})\pi},
  \qquad
  \widehat{e}_i(x) = \int_0^1
  \sqrt{2}\cos\bigl((i-\tfrac{1}{2})\pi\tau\bigr)\,dx(\tau),
$$
where the integral is evaluated from the increments of the clip over
the frequency grid.  As $\widehat{e}_i(x)$ depends on $x$ only through
its increments, the projected model is unchanged by the addition of a
constant to a clip.  Consequently, the condition $x(0)=0$ need not be
imposed on the data, and the fitted model is insensitive to the
overall level of the log power spectral density, which 
corresponds to the loudness of a clip.
 
\begin{remark}[Choice of smoother]
\label{rmk:smoother}
The dimension $d$ is a smoothing parameter where a small
choice of $d$ retains
only the coarse shape of each log power spectral density.  As the data
$Y_{m,n,t}$ themselves change with $d$, values of the objective
function are not comparable across different choices of $d$.  If the
clips are instead smoothed by a kernel, as in \cite{KASHLAK_THMM}, and
the norm $\|\cdot\|_{\mathcal{H}_\mu}$ is evaluated by finite
differences over a grid of $d+1$ frequencies, then
\eqref{eqn:workModel} applies with $Y_{m,n,t}$ the vector of scaled
increments of the smoothed clip.  These increments are correlated, so
that $g_s$ is then a projected likelihood only and \eqref{eqn:elbo} is a
lower bound for the projected model and not for the data.

From a functional data standpoint,
the $d$-coordinate likelihood ratios form a martingale 
in $d$ that converges to the Cameron–Martin density 
$d\mu_s/d\mu$. The projected model's state posteriors 
therefore converge, for a fixed noise scale $\veps$, 
to those of the infinite-dimensional model 
on the raw clips. 
\end{remark}

In order to define the variational distributions to optimize
over, we take the established approach of truncating the 
otherwise unbounded state spaces for piece $\mathcal{P}$ and
opera $\mathcal{O}$.
Specifically,
we fix truncation levels $\bar{P}$ for the piece types and $\bar{O}$ for
the opera clusters.  Of note, the model itself is not truncated,
but, in fact, the
variational distribution places no mass on
$\mathcal{P}_{m,n}>\bar{P}$ or $\mathcal{O}_m>\bar{O}$
\citep{BLEI2006}.  We write
$\beta = (\beta_1,\ldots,\beta_{\bar{P}},\beta_{\bar{P}+1})$ where,
with a slight abuse of notation, $\beta_{\bar{P}+1}$ now denotes the
total mass of the piece types beyond the truncation, and similarly for
each $\pi_o^{(k)}$.  By the definition of the Dirichlet process,
$$
  \pi_o^{(k)}\,|\,\beta \dist
  \text{Dir}\bigl(\alpha_0\beta_1,\ldots,\alpha_0\beta_{\bar{P}},
  \alpha_0\beta_{\bar{P}+1}\bigr).
$$
The variational distribution is
$q = q(\Theta_G)\prod_{m=1}^{M}
q(\Theta_{L,m})$ with
\begin{align*}
  q(\omega) &: \quad \omega_o' \dist \distBeta{a_o}{b_o}
     \text{ independently for } o<\bar{O},
     \quad \omega_{\bar{O}}'=1, \\
  q(\pi_o^{(k)}) &= \text{Dir}(\nu_{o,k}),
     \quad \nu_{o,k}\in\real_+^{\bar{P}+1},
     \quad o=1,\ldots,\bar{O},~k=0,\ldots,\bar{P}, \\
  q(\sigma_p) &= \text{Dir}(\zeta_{p,0}),
     \quad
  q(B_p(s,\cdot)) = \text{Dir}(\zeta_{p,s}),
     \quad \zeta_{p,s}\in \real_+^{S},
     \quad p=1,\ldots,\bar{P},~s=1,\ldots,S,
\end{align*}
where $\omega_o = \omega_o'\prod_{l<o}(1-\omega_l')$ are the
stick-breaking weights of $\omega\dist\text{GEM}(\eta)$.  The top-level
weights $\beta$ and the functional state means 
$h_1,\ldots,h_S\in\mathcal{H}_\mu$ are treated as
point estimates as no conjugate update is available for $\beta$
\citep{JOHNSON2014} and borrowing the THMM approach 
for the $h$'s from \cite{KASHLAK_THMM}.  All
remaining global factors, for $o>\bar{O}$ or $p>\bar{P}$, are set equal
to their priors and contribute nothing to the objective.

\subsubsection{Updating local variables}

We first establish updates for the expectation
of our local, opera specific, variables 
$\Theta_{L,m} = 
(\mathcal{O}_m,\mathcal{P}_{m,\cdot},\mathcal{S}_{m,\cdot,\cdot})$ 
given the global variables.  This is a variational inference
version of the E-step 
of the EM algorithm or the forward/backward passes in the 
Baum-Welch algorithm to update our expectation regarding the
latent cluster labels and hidden Markov states.
Let $\psi(\cdot) = \Gamma'(\cdot)/\Gamma(\cdot)$ 
denote the digamma function and write
$\nu_{o,k,\cdot}=\sum_{p=1}^{\bar{P}+1}\nu_{o,k,p}$ and
$\zeta_{p,s,\cdot}=\sum_{s'=1}^{S}\zeta_{p,s,s'}$.  
The local updates
depend on the global variables only through
\begin{align}
  \log\tilde\omega_o &=
    \bigl\{\psi(a_o)-\psi(a_o+b_o)\bigr\}\mathbbm{1}\{o<\bar{O}\}
    + \sum_{l=1}^{o-1}\bigl\{\psi(b_l)-\psi(a_l+b_l)\bigr\},
    \nonumber\\
  \log\tilde\pi_o^{(k)}(p) &= \psi(\nu_{o,k,p})-\psi(\nu_{o,k,\cdot}),
    \label{eqn:expParams}\\
  \log\tilde\sigma_p(s) &= \psi(\zeta_{p,0,s})-\psi(\zeta_{p,0,\cdot}),
  \qquad
  \log\tilde B_p(s,s') = \psi(\zeta_{p,s,s'})-\psi(\zeta_{p,s,\cdot})
    \nonumber
\end{align}
which come from properties of the Dirichlet distribution 
along with the formula
$\tilde\omega_o = \exp( \mathbb{E}_q[\log \omega_o] )$ and similarly
for the other terms.  
These are sub-normalised resulting from Jensen's 
inequality; e.g. $\sum_{s'}\tilde B_p(s,s')<1$, which in practice
implies that a piece type whose transition structure is poorly 
determined is penalised relative to a sharply determined one.
This mechanism underlies the recovery  of the
correct number of latent piece types  
in the simulations of Section~\ref{sec:simulation}, 
but does not stop the saturation of the piece types 
in the real data of Section~\ref{sec:musicClust}.

Given the global variables, the optimal local variables are
\begin{multline*}
  q(\mathcal{O}_m=o,\mathcal{P}_{m,\cdot}=p_\cdot,
    \mathcal{S}_{m,\cdot,\cdot}=s_{\cdot,\cdot})\\
  \propto{}
  \tilde\omega_o\prod_{n=1}^{N_m}\Bigl[
  \tilde\pi_o^{(p_{n-1})}(p_n)\,
  \tilde\sigma_{p_n}(s_{n,1})\,
  \ell_{s_{n,1}}(X_{m,n,1})
  \times
  \prod_{t=2}^{T_{m,n}}
  \tilde B_{p_n}(s_{n,t-1},s_{n,t})\,
  \ell_{s_{n,t}}(X_{m,n,t})\Bigr],
\end{multline*}
with $p_0=0$, which is computed exactly by three nested passes.

Considering the clip level (I),
for each piece $(m,n)$ and each candidate piece
type $p\le\bar{P}$, writing $T=T_{m,n}$ and $x_t=X_{m,n,t}$, 
we run the
forward and backward recursions (eschewing the usual 
alpha/beta pass notation) to get
\begin{align*}
  u_1(s) &= \tilde\sigma_p(s)\,\ell_s(x_1),
  &
  u_t(s') &= \Bigl[\sum_{s=1}^{S}u_{t-1}(s)\tilde B_p(s,s')\Bigr]\ell_{s'}(x_t),
  \\
  v_T(s) &= 1,
  &
  v_t(s) &= \sum_{s'=1}^{S}\tilde B_p(s,s')\,\ell_{s'}(x_{t+1})\,v_{t+1}(s').
\end{align*}
These are the forward and backward variables of the Baum--Welch
algorithm for a piece of type $p$, but these are
with sub-normalised expected
parameters $\tilde\sigma_p$ and $\tilde B_p$ in place of $\sigma_p$
and $B_p$.  Therefore, these are not themselves probabilities, but the
ratios below in \eqref{eqn:clipMarg} are.
Next, denote
\begin{align}
  \label{eqn:clipMarg}
  \begin{split}
  Z_{m,n}(p) = \sum_{s=1}^{S}u_T(s),
  ~
  r_{m,n,t}(s\,|\,p) = \frac{u_t(s)v_t(s)}{Z_{m,n}(p)},
  ~\\
  \xi_{m,n,t}(s,s'\,|\,p) =
  \frac{u_{t-1}(s)\tilde B_p(s,s')\ell_{s'}(x_t)v_t(s')}{Z_{m,n}(p)} .
  \end{split}
\end{align}
Here $Z_{m,n}(p)$ is the variational analogue of the piece likelihood
\eqref{eqn:pieceLik}, and $r$ and $\xi$ are the marginal and pairwise
probabilities of the clip states for piece $(m,n)$ of type $p$.

Considering the piece level (II),
for each opera $m$ and each candidate cluster
$o\le\bar{O}$, writing $N=N_m$, we run the same forward
and backward passes over the
pieces with $Z_{m,n}(p)$ in the role of the emission function
resulting in similar equations as for level (I),
\begin{align*}
  U_1(p) &= \tilde\pi_o^{(0)}(p)\,Z_{m,1}(p),
  &
  U_n(p') &= \Bigl[\sum_{p=1}^{\bar{P}}U_{n-1}(p)\tilde\pi_o^{(p)}(p')\Bigr]Z_{m,n}(p'),
  \\
  V_N(p) &= 1,
  &
  V_n(p) &= \sum_{p'=1}^{\bar{P}}\tilde\pi_o^{(p)}(p')\,Z_{m,n+1}(p')\,V_{n+1}(p'),
\end{align*}
where we set
\begin{align}
  \label{eqn:pieceMarg}
  \begin{split}
  Z_m(o) = \sum_{p=1}^{\bar{P}}U_N(p),
  \quad
  \rho_{m,n}(p\,|\,o) = \frac{U_n(p)V_n(p)}{Z_m(o)},
  \\
  \chi_{m,n}(k,p\,|\,o) =
  \frac{U_{n-1}(k)\tilde\pi_o^{(k)}(p)Z_{m,n}(p)V_n(p)}{Z_m(o)}
  \end{split}
\end{align}
for $n\ge2$, with $\chi_{m,1}(0,p\,|\,o)=\rho_{m,1}(p\,|\,o)$ for the
start state.

Lastly, for the opera level (III),
the cluster probabilities and the marginal piece
type probabilities are, respectively,
\begin{equation}
  \label{eqn:operaMarg}
  \kappa_m(o) = q(\mathcal{O}_m=o)
  = \frac{\tilde\omega_o Z_m(o)}{\sum_{o'=1}^{\bar{O}}\tilde\omega_{o'}Z_m(o')},~
  w_{m,n}(p) = q(\mathcal{P}_{m,n}=p)
  = \sum_{o=1}^{\bar{O}}\kappa_m(o)\rho_{m,n}(p\,|\,o).
\end{equation}

\subsubsection{Updating global variables}

We next establish the global variable 
$\Theta_G = (\beta,\omega,\pi,\phi,h,\veps)$ updates given 
our local variables, which apply across the entire dataset.  
This is akin to the M-step of 
the EM algorithm or the reestimation step in Baum-Welch,
but now within our variational framework.
In the usual conjugate prior sense,
each Dirichlet and beta factor is updated by adding expected counts to
its prior parameters where each count is weighted by the
probabilities of the levels above it.  For the opera clusters, with
$M_o=\sum_{m=1}^{M}\kappa_m(o)$ being the expected 
number of operas of type $o$,
\begin{equation}
  \label{eqn:updOmega}
  a_o = 1+M_o,
  ~
  b_o = \eta+\sum_{o'=o+1}^{\bar{O}}M_{o'},
  ~ o=1,\ldots,\bar{O}-1 .
\end{equation}
For the transitions between piece types,
\begin{equation}
  \label{eqn:updPi}
  \nu_{o,k,p} = \alpha_0\beta_p +
  \sum_{m=1}^{M}\kappa_m(o)\sum_{n=1}^{N_m}\chi_{m,n}(k,p\,|\,o)
  ~\text{ for }p\le\bar{P}, ~
  \nu_{o,k,\bar{P}+1} = \alpha_0\beta_{\bar{P}+1}.
\end{equation}
For the THMM parameters of piece type $p$,
\begin{equation}
  \label{eqn:updZeta}
  \zeta_{p,0,s} = \lambda_{0,s} +
  \sum_{m,n}w_{m,n}(p)\,r_{m,n,1}(s\,|\,p),
  ~
  \zeta_{p,s,s'} = \lambda_{s,s'} +
  \sum_{m,n}w_{m,n}(p)\sum_{t=2}^{T_{m,n}}\xi_{m,n,t}(s,s'\,|\,p).
\end{equation}
For the state means, the weighted average estimator from
\cite{KASHLAK_THMM}
in our current notation
becomes
\begin{equation}
  \label{eqn:updMean}
  h_s = \frac{\sum_{m,n,t}c_{m,n,t}(s)X_{m,n,t}}{\sum_{m,n,t}c_{m,n,t}(s)},
  ~
  c_{m,n,t}(s) = q(\mathcal{S}_{m,n,t}=s)
  = \sum_{p=1}^{\bar{P}}w_{m,n}(p)\,r_{m,n,t}(s\,|\,p),
\end{equation}
which lies in $\mathcal{H}_\mu$ as the smoothed clips do.

In the coordinates of the projected model, \eqref{eqn:updMean} is
\begin{equation}
  \label{eqn:coordMean}
  \theta_s = \frac{\sum_{m,n,t}c_{m,n,t}(s)\,Y_{m,n,t}}
                  {\sum_{m,n,t}c_{m,n,t}(s)},
  \qquad
  h_s = \sum_{i=1}^{d}\theta_{s,i}\,e_i .
\end{equation}
The noise scale is then updated to the weighted mean squared residual
of the coordinates,
\begin{equation}
  \label{eqn:updEps}
  \varepsilon^2 = \frac{1}{d\,T_{\mathrm{tot}}}
  \sum_{m,n,t}\sum_{s=1}^{S}c_{m,n,t}(s)\,\bigl|Y_{m,n,t}-\theta_s\bigr|^2,
  \qquad
  T_{\mathrm{tot}} = \sum_{m=1}^{M}\sum_{n=1}^{N_m}T_{m,n},
\end{equation}
with $\theta_s$ taken from \eqref{eqn:coordMean}.  Together,
\eqref{eqn:coordMean} and \eqref{eqn:updEps} maximise the term
$\sum_{m,n,t}\sum_{s} c_{m,n,t}(s) \log g_s(Y_{m,n,t})$ of the objective
function over $(\theta_1,\ldots,\theta_S,\varepsilon^2)$, and no other
term depends on these parameters.  Like $\beta$ and the state means,
$\varepsilon^2$ is treated as a point estimate in this framework.

Lastly, $\beta$ is updated by increasing
\begin{equation}
  \label{eqn:updBeta}
  J(\beta) =
  (\gamma-1)\log\beta_{\bar{P}+1}
  - \sum_{p=1}^{\bar{P}-1}\log\Bigl(1-\sum_{l=1}^{p}\beta_l\Bigr)
  + \sum_{p=1}^{\bar{P}+1}\Bigl\{
    \alpha_0\beta_p E_p
    - \bar{O}(\bar{P}+1)\log\Gamma(\alpha_0\beta_p)\Bigr\}
\end{equation}
over the simplex where
$E_p=\sum_{o=1}^{\bar{O}}\sum_{k=0}^{\bar{P}}\log\tilde\pi_o^{(k)}(p)$.
The first two terms are, up to an additive constant, the logarithm
of the truncated $\text{GEM}(\gamma)$ density of $\beta$ and the last is the expected
logarithm of the Dirichlet densities of the rows $\pi_o^{(k)}$.  There
is no closed form maximiser for $\beta$, 
but $J$ is smooth and, thus, is readily
increased by a quasi-Newton step under the parametrisation
$\beta_p\propto e^{y_p}$, noting that
the partial derivative with respect to 
${\beta_p}$ of the final sum is
$\alpha_0\{E_p-\bar{O}(\bar{P}+1)\psi(\alpha_0\beta_p)\}$.

\subsubsection{Optimization of the objective function}
Immediately after a local update, the evidence lower bound
(ELBO) is
\begin{align}
  \label{eqn:elbo}
  \mathcal{L} ={}&
  \sum_{m=1}^{M}\log\Bigl\{\sum_{o=1}^{\bar{O}}\tilde\omega_oZ_m(o)\Bigr\}
  + \log p(\beta)
  - \sum_{o=1}^{\bar{O}-1}\text{KL}\bigl(
      \distBeta{a_o}{b_o}\,\|\,\distBeta{1}{\eta}\bigr)
  \nonumber\\
  &- \sum_{o=1}^{\bar{O}}\sum_{k=0}^{\bar{P}}\text{KL}\bigl(
      \text{Dir}(\nu_{o,k})\,\|\,\text{Dir}(\alpha_0\beta)\bigr)
  - \sum_{p=1}^{\bar{P}}\sum_{s=0}^{S}\text{KL}\bigl(
      \text{Dir}(\zeta_{p,s})\,\|\,\text{Dir}(\lambda_s)\bigr),
\end{align}
where $\log p(\beta)$ is given by the first two terms of
\eqref{eqn:updBeta} and, for $a,b\in(0,\infty)^K$ with
$a_\cdot=\sum_ia_i$ and $b_\cdot=\sum_ib_i$,
$$
  \text{KL}\bigl(\text{Dir}(a)\,\|\,\text{Dir}(b)\bigr) =
  \log\frac{\Gamma(a_\cdot)}{\Gamma(b_\cdot)}
  - \sum_{i=1}^{K}\log\frac{\Gamma(a_i)}{\Gamma(b_i)}
  + \sum_{i=1}^{K}(a_i-b_i)\bigl\{\psi(a_i)-\psi(a_\cdot)\bigr\}.
$$
None of the updates above can decrease $\mathcal{L}$, which gives
both a convergence criterion and a sanity check 
on an implementation.  The
complete procedure is summarised in Algorithm~\ref{alg:vi}.  
One pass
through the data
costs $O(\bar{P}S^2\sum_{m,n}T_{m,n})$ operations at the clip level,
which dominates the $O(\bar{O}\bar{P}^2\sum_mN_m)$ operations
at the piece level.
This dominance is specific to our setting where the number of
clips vastly outnumbers the number of pieces.  While this
has to be true, other data settings could be considered with 
very short clip sequences and long piece sequences.
Table~\ref{tab:runtime} displays the compute times
for three simulated and one real dataset to be discussed
in the subsequent sections.  Timing tests were performed
on an Intel Core i7-7567U at 3.5 GHz on a single core 
with 4 threads.

After convergence, the opera clusters are
assigned by
$\arg\max_o\kappa_m(o)$.
Finally,
the most probable sequences of piece types and clip states are found
by the Viterbi algorithm \citep{VITERBI1967,LEMBER2014}, which
replaces each sum in the forward recursions of the clip and piece
levels by a maximum and then traces back the maximising states.

\begin{algorithm}[t]
\caption{Structured variational inference for the shared-state
hierarchical hidden Markov mixture}
\label{alg:vi}
\begin{algorithmic}[1]
  \REQUIRE smoothed clips $X_{m,n,t}\in\mathcal{H}_\mu$; truncation
    levels $\bar{P}$, $\bar{O}$; number of clip states $S$;
    hyperparameters $\gamma$, $\alpha_0$, $\eta$, $\lambda$.
  \STATE Initialise $h$, $\beta$, $\zeta$, $\nu$, $a$, $b$
    (see Remark~\ref{rmk:practical}).
  \REPEAT
    \STATE Compute the expected parameters \eqref{eqn:expParams}.
    \FOR{each piece $(m,n)$ and each piece type $p\le\bar{P}$}
      \STATE Clip-level forward--backward pass:
        $Z_{m,n}(p)$, $r_{m,n,t}(\cdot\,|\,p)$,
        $\xi_{m,n,t}(\cdot,\cdot\,|\,p)$ from \eqref{eqn:clipMarg}.
    \ENDFOR
    \FOR{each opera $m$ and each cluster $o\le\bar{O}$}
      \STATE Piece-level forward--backward pass:
        $Z_m(o)$, $\rho_{m,n}(\cdot\,|\,o)$,
        $\chi_{m,n}(\cdot,\cdot\,|\,o)$ from \eqref{eqn:pieceMarg}.
    \ENDFOR
    \STATE Opera level: $\kappa_m(o)$ and $w_{m,n}(p)$ from
      \eqref{eqn:operaMarg}.
    \STATE Evaluate $\mathcal{L}$ from \eqref{eqn:elbo}.
    \STATE Update $(a,b)$ by \eqref{eqn:updOmega}, $\nu$ by
      \eqref{eqn:updPi}, $\zeta$ by \eqref{eqn:updZeta}, and $h$ by
      \eqref{eqn:updMean}.
    \STATE Update $\beta$ by an ascent step on $J$ in
      \eqref{eqn:updBeta}.
  \UNTIL{the increase in $\mathcal{L}$ falls below a tolerance}
\end{algorithmic}
\end{algorithm}

\begin{remark}[Practical considerations]
\label{rmk:practical}
There are many practical considerations when implementing 
Algorithm~\ref{alg:vi} on real data.

(i) \emph{Initialisation.}  The objective \eqref{eqn:elbo}
has many local optima and,
given a poor start, the opera level tends to collapse into a
single cluster.  We therefore initialise from the bottom up.
That is, the means $h_s$ are initialised by k-means clustering 
of the pooled clips, 
the piece types are initialised from a number of passes 
through the data with $\kappa_m(o)=1/\bar{O}$ held fixed, and
the opera clusters are initialised 
from a clustering of the resulting expected
transition counts $\sum_n\chi_{m,n}$ of each opera.

(ii) \emph{Tempering.}  As a piece contains hundreds of clips, the
values of $\log Z_{m,n}(p)$ differ greatly between piece types, and
$w_{m,n}$ is close to a point mass after the first pass through 
the data.  Replacing
$Z_{m,n}(p)$ by $Z_{m,n}(p)^{1/\iota}$ in the piece-level pass, with
$\iota$ decreasing to $1$, tempers this concentrating behavior.
However, $\mathcal{L}$ is 
monotone only once $\iota=1$.
This is in the spirit of deterministic annealing 
\citep{UEDA1998,KATAHIRA2008}, 
but only applied to the troublesome piece-level of the SSHHMM.

(iii) \emph{Numerical stability.}  The recursions should be run on
the logarithmic scale, or with rescaling at each step.
This is standard in many such probabilistic 
models including the work of
\cite{KASHLAK_THMM}.

(iv) \emph{Scale of the noise.}  In the infinite dimensional model the
noise scale cannot be estimated from a likelihood, since
$\mu^{\varepsilon}$ and $\mu^{\varepsilon'}$ are mutually singular for
$\varepsilon\ne\varepsilon'$.  In the projected model it is identified,
and is estimated by \eqref{eqn:updEps}.  It acts as a temperature on
the clip level, as every $\log Z_{m,n}(p)$ scales with
$1/\varepsilon^2$.  Should consecutive clips be more strongly
dependent than the model allows, the clip-level evidence will remain
overconfident at the estimated scale, and the tempering of (ii) may be
retained with $\iota>1$.

(v) \emph{Stochastic updates.}  For a large collection, the global
factors may instead be updated from a random subset of operas at each
pass using the natural gradient steps of \cite{HOFFMAN2013}.
However, in our data analysis, we pass through the entire
dataset at each iteration.
\end{remark}

\begin{table}[]
    \centering
    \begin{tabular}{lrccr}
       \hline\hline
       $M$ & $T_\text{tot}$ & data & passes & time (sec) \\
       60 & 1,075,921& real & 47 & 99.0 \\
       10 & 30,000   & sim  & 66 &  4.8 \\
       30 & 88,000   & sim  & 47 &  9.1 \\
       60 & 241,000  & sim  & 78 & 38.0 \\
      \hline\hline
    \end{tabular}
    \caption{Computation times for a single fitting of 
    the SSHHMM to real and simulated data of varying sizes.}
    \label{tab:runtime}
\end{table}

\section{Simulation Study}
\label{sec:simulation}

\subsection{Data Generation}

To test the ability of the proposed structured 
variational inference algorithm
to fit the SSHHMM model to data, we consider simulated data
on par with the opera data analyzed below in 
Section~\ref{sec:musicClust}.  
The two settings considered here are (1) where all parameters
are fixed except for the noise scale $\veps$ of Gaussian 
measure $\mu^\veps$ and (2) where all parameters are 
fixed except for $M$, the number of operas.
In both cases, we simulate a dataset as described in 
Section~\ref{sec:dataModel} with the following choices.
For the sizes of the latent variable spaces,
the total number of distinct opera clusters is $3$,
distinct piece types is $4$, and distinct clip states is $6$.
The dimension of the clips is $d=5$ coordinates
in the basis corresponding to the Wiener process.
The number of pieces per opera $N_m$ is chosen 
uniformly at random from $\{20,21,\ldots,40\}$,
and the number of clips per piece $T_{m,n}$ is
chosen uniformly at random from $\{50,51,\ldots,150\}$.
Under setting (1), the number of operas $M$ is fixed at 30,
and under setting (2), we consider $M=10,20,40,80$.
For the noise scale $\veps$, it is fixed at $\veps=1$ under
setting (2) and varies over $\veps=0.25,0.5,0.75,1.0,1.5,2.0$
under setting (1).

Given all of these parameter settings, 
50 replicates of each 
dataset are randomly generated for each of the 10 
different test cases.
First, the latent variables are generated as follows.
The simulated clip-state means $h_s\dist\distNormal{0}{I_d}$, 
initial probabilities $\sigma_p\dist\mathrm{Dir}(1,\ldots,1)$,
clip-state transition matrix $B_p = 0.5I_S + 0.5R_p$ where each row 
of $R_p$ is an independent draw from $\mathrm{Dir}(0.3,\ldots,0.3)$,
and both initial and all transition probabilities at the piece-level 
drawn independently from $\mathrm{Dir}(0.3,\ldots,0.3)$.
The choice for the clip-transitions to have a strong diagonal was
made from the observation on the opera data (and similarly on 
the jazz data of Appendix~\ref{app:dixie}) that the fitted 
diagonal elements were all greater than 0.5; i.e. a clip state 
persists for more than half a second.  In contrast, the piece 
transitions were chosen to have sparser rows that will differ 
from opera to opera and hence mimic a hidden signature for 
each given opera in our simulated data.

Given all of the parameters and latent variables, the actual 
data is generated as follows.
The three opera clusters are assigned at random by permuting 
a vector with $M/3$ labels 1, 2, and 3 rounded so that each 
simulation is generated from a roughly 
balanced set of cluster labels.
For each opera, a Markov chain for the piece sequence is 
generated from $A_o$.  Then, for each piece, another Markov
chain is generated from $B_p$.  Finally, each clip is 
simulated as $Y_{m,n,t} = h_s + \veps z_{m,n,t}$ for
$z_{m,n,t}\dist\distNormal{0}{I_d}$.

\subsection{Simulation Results}

For each of the 500 datasets, being 50 random datasets from each
of the 10 setting, the SSHHMM was fit as per Algorithm~\ref{alg:vi}.
For comparison sake, the SSHHMM was also fit with no Markov order, 
which is when all of the rows of the transition matrices are 
forced to be identical thus replacing the Markovian state 
sequence with a unordered mixture model. 
As a general baseline, k-means was used to cluster the clips
as well as an oracle which was given all of the correct
(global) model parameters used to generate the data.  
Given these model parameters, one step of 
the local updates was run and the label that maximized the
posterior probability was assigned to each clip, piece, and 
opera.

For the parameter choices when fitting the SSHHMM to the 
simulated datasets, the number of clip states was chosen 
to be the correct number $S=6$.  The truncation levels 
for the pieces and operas were, respectively,
$\bar{P}=8$ and $\bar{O}=6$ being both twice the value used
to simulate these datasets.
The various concentration parameters were set to be 
$\gamma = 1$, $\alpha_0 = 10$, $\eta = 1$ and $\lambda = 1$.
The SSHHMM was initialized via a short k-means run of
20 iterations.
For tempering as in Remark~\ref{rmk:practical} (ii), 
$\iota_k = 50^{1 - (k-1)/20}$ for the first $k=1,\ldots,20$
passes through the data and $\iota_k=1$ for $k>20$.
The threshold for convergence was set to $10^{-6}$.
Lastly, 5 random restarts were performed for each run and
the fitted model with highest $\mathcal{L}$ is kept as the
best fitted model.
Empirically speaking, 
it appears that such random restarts are very necessary
for good performance to avoid suboptimal fits.
Here, we use 5 random fits, but for the real data 
in Section~\ref{sec:musicClust}, we use 20.

The main performance metric is the adjusted Rand index (ARI)
between the predicted latent states and the true 
states generated in each simulated dataset
\citep{HUBERT1985partitions}.  
For selecting
the most likely hidden state in an HMM, the standard approach
is Viterbi decoding \citep{VITERBI1967,LEMBER2014}, 
which ascertains the \textit{jointly} most likely state sequence. 
However, in this work, we also consider directly choosing the 
\textit{marginally} most probable hidden labels, which is choosing
the entries that maximize $w_{m,n}(p)$ in Equation~\ref{eqn:operaMarg}
for each piece $(m,n)$.  While arguably Viterbi is the correct
way to decode the hidden labels, we see below in the 
simulations that simply choosing the hidden state that maximizes
the marginal probability returns stronger ARI values when the 
noise level is high.  We conjecture that high noise results in 
overlapping states, which in turn means that the Viterbi path
is relying too much on the Markov transitions to disambiguate the
hidden states.

\begin{figure}
    \centering
    \includegraphics[width=0.95\linewidth]{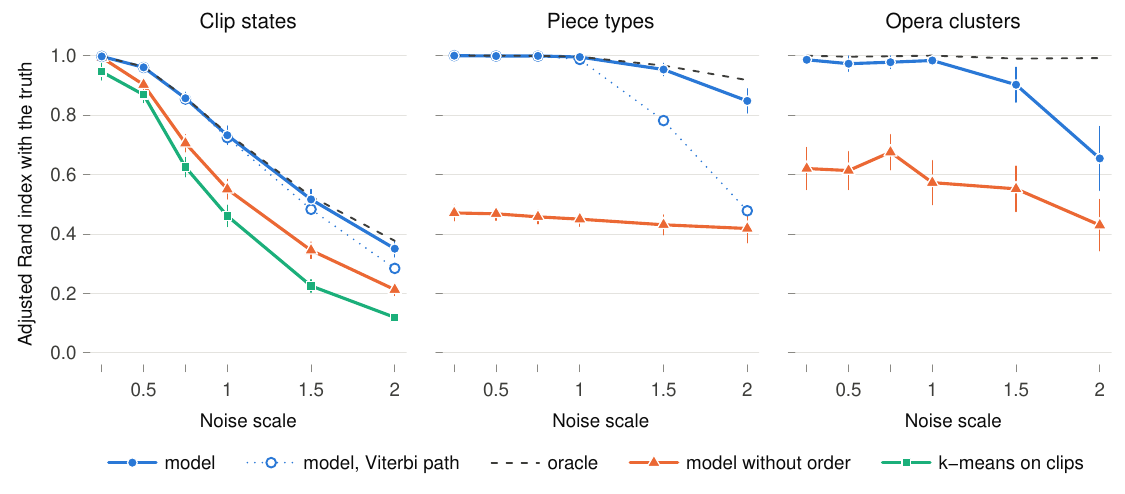}
    \caption{ARI values for the simulated dataset under
    increasing noise scales for the clip, piece, 
    and opera levels.}
    \label{fig:simNoise}
\end{figure}

Figure~\ref{fig:simNoise} highlights the results of our simulations
where the noise scale varies across $\veps=0.25,0.5,0.75,1.0,1.5,2.0$.
At all levels (clip, piece, opera), we see that fitting an SSHHMM
without any Markov ordering results in a worse overall ARI with 
the only exception being identifying clip-states under very low
noise, where both SSHHMMs regardless of order achieve near 
100\% accuracy.  At the clip level, increasing noise leads to an 
expected gradual decrease in the ARI.  The piece level and opera level have
similar behaviours, but remain stable near 100\% recovery until 
the noise scale exceeds $\veps=1$.  The performance of 
Viterbi vs marginal selection of the hidden states is roughly 
equivalent at the clip level, but starts to suffer severely at 
the piece level once the noise scale increases past that 
$\veps=1$ threshold.  With respect to the oracle performance, 
our SSHHMM with order achieves nearly the same performance at the 
clip level, suffers only a bit at the piece-level under high noise,
and suffers more at the opera level under high noise.  
At the opera level, the oracle always achieves near 100\% recovery.

\begin{figure}
    \centering
    \includegraphics[width=0.95\linewidth]{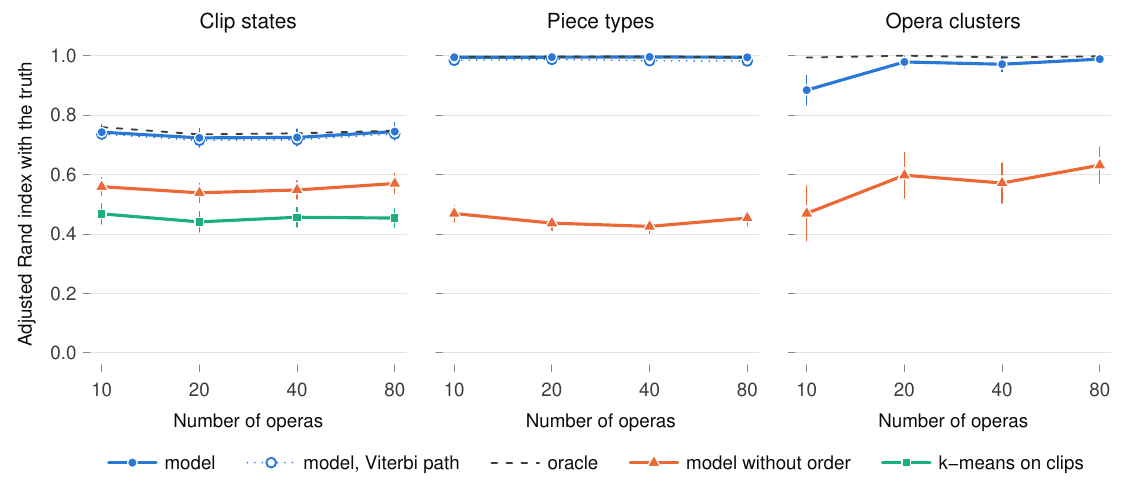}
    \caption{ARI values for the simulated dataset under
    increasing opera sample sizes for the clip, piece, 
    and opera levels.}
    \label{fig:simOpera}
\end{figure}

Figure~\ref{fig:simOpera} shows the results of varying the 
sample size with respect to the number of operas $M=10,20,40,80$ 
considered when $\veps=1$ is fixed.  For our competing methods,
we see the worst ARI performance coming from k-means at the clip 
level.  Similar to the varying noise simulations, the unordered 
SSHHMM performs uniformly worse than the full Markovian SSHHMM.
Of course, the simulated data was generated by hidden Markov chains,
so this is to be expected.  
At the clip and piece levels, the change in $M$ does not drastically 
affect the ARI, and our full SSHHMM coincides closely with the oracle.
At the opera level, once the sample size is $M = 20$ or larger, 
the recovery of the opera labels is nearly identical to the oracle.
In the following real-data analysis, we constructed a dataset
comprised of $M=60$ operas to consider.
With respect to estimation of the noise scale, the 
$\hat\veps$ column in Table~\ref{tab:simPerformance}
shows that $\veps$ is estimated to at least 3 digits in all settings.
This empirically highlights Remark~\ref{rmk:practical} (iv) and
Equation~\ref{eqn:updEps}.

Beyond ARI, we also consider how often the number of distinct 
piece-types and opera-types selected coincides with the true
number of piece and opera types and the accuracy of estimating
the clip-state means, $h$, and transition matrices, $A$ and $B$,
in root mean squared error and total variation distance, respectively.
The results are detailed in Table~\ref{tab:simPerformance}.
Over the 50 replications, the correct $P=4$ piece types is 
typically recovered except in the high noise ($\veps=2$) setting.
For the correct $O=3$ opera types, the fitted models
are seen to overestimate the number
of distinct opera states when $M$ is small and underestimate the
number of distinct opera states when $\veps$ is large.  The 
former behavior is due to the small sample size not having 
enough representatives from each cluster to group
similar operas whereas the latter 
stems from the noisy states overlapping and coalescing.  
The total variation error of the estimated transition probabilities
follows the expected pattern that smaller sample size $M$ and
larger noise $\veps$ results in a worse total variation between
estimation and truth.

\begin{table}[]
    \centering
    \begin{tabular}{ll|cccccccc}
    \hline\hline
    $M$ & $\veps$ & $\hat\veps$
    & $[P=4]$ & $[O=3]$ & $[O<3]$ & $[O>3]$  
    & $h$ (RMSE) & $B$ (TV) & $A$ (TV)
    \\  
    \hline
   10 & 1 & 0.999 & 49  &  31 & 2 & 17& 0.068 & 0.040 & 0.163 \\
   20 & 1 & 0.999 & 50  &  43 & 1 & 6 & 0.041 & 0.029 & 0.099 \\
   40 & 1 & 1.000 & 50  &  49 & 0 & 1 & 0.055 & 0.029 & 0.069 \\
   80 & 1 & 1.000 & 49  &  47 & 0 & 3 & 0.016 & 0.016 & 0.046 \\
   \arrayrulecolor{gray}\hline
   30 & 0.25 & 0.250 & 50  &  48 & 0 & 2 & 0.002 & 0.009 & 0.077 \\
   30 & 0.5  & 0.500 & 49  &  44 & 2 & 4 & 0.015 & 0.012 & 0.083 \\
   30 & 0.75 & 0.750 & 50  &  45 & 1 & 4 & 0.023 & 0.014 & 0.081 \\
   30 & 1    & 0.999 & 50  &  45 & 0 & 5 & 0.019 & 0.020 & 0.080 \\
   30 & 1.5  & 1.498 & 46  &  39 & 8 & 3 & 0.064 & 0.060 & 0.122 \\
   30 & 2    & 1.994 & 33  &  25 & 25& 0 & 0.157 & 0.171 & 0.288 \\
   \hline\hline
    \end{tabular}
    \caption{Performance of the 10 simulations with 
    respect to the recovery of the correct number of latent states,
    the clip means in root mean squared error, and the average 
    total variation distance for the rows of the transition matrices.}
    \label{tab:simPerformance}
\end{table}

\section{Opera Analysis}
\label{sec:musicClust}

\subsection{The Opera Dataset}
\label{sec:operaDataset}

The dataset under consideration
that motivated the creation of the SSHHMM
consists of $M=60$ full 
length operas, which are listed in full
in Table~\ref{tab:operaList} in Appendix~\ref{app:notation}.
Each comes with between $N_m=22$ and $N_m=70$ pieces
of music ordered as they occur in the opera, with the
median length being $38$.  This results in an overall 
count of 2317 individual pieces of music clocking in 
at about 149.5 hours.  Each of these
pieces of music was split into half-second clips, which
totaled 1,075,921 half-second clips in all.
Each of these clips was transformed using the log
Welch's power spectral density (wPSD)
using 128 samples per segment implying 65 frequency bins
for the spectra.  Each clip came from a wav file sampled at 
48 kHz resulting in bin spacing of 375 Hz.
The wPSD curves were cut at 10 kHz as anything above 
12 kHz
is likely to be recording noise or artifacts, 
so the cut was slightly below as a margin of error.
For each piece, the wPSD curves were further centred 
by the mean log spectrum over the entire opera recording.
And lastly, the truncation to 10 kHz resulted in 26 
frequency bins---i.e. $26\times375 = 9750 < 10000$---and that
representation of the wPSD data was smoothed by 
projection onto $d=20$ coordinates as discussed 
above in Section~\ref{sec:modelFit} and 
specifically in Remark~\ref{rmk:smoother}.
Note that the DC bin, i.e. the bin corresponding
to 0 Hz, was removed from this analysis, since it 
does not contain any musical information about the 
signal and is typically filtered out during playback.

The consequence of our use of Welch's transform 
is that our 128-sample segments are about 2.67 ms long,
so each half-second clip gives  roughly 190 non-overlapping 
segments.  Hence, the overall spectral power average has a 
relatively low variance.  In contrast, the resolution of 375 Hz
is too wide to identify pitch information, harmony, and key.
Instead, this analysis focuses on the timbre and texture
of each clip.  Roughly, timbre corresponds to how two 
instruments sound different to the human ear even if 
they are playing the same note at the same volume.
Texture corresponds to how many musical lines are 
playing simultaneously and how they interact with each
other.  Both timbre and texture are considered in the
toy analysis of Appendix~\ref{app:dixie} where 
a classic jazz composition is partitioned by the 
THMM into states that roughly correspond to different
instruments (timbre) as well as whether we have a 
solo instrument with background percussion or a 
full ensemble or otherwise (texture).
Alternative choices for signal processing would 
result in a different post-processed dataset and 
different model fits, but such an extensive signals
analysis is not considered in this work.

The choice to centre by the mean log spectrum over each 
opera recording comes from standard approaches to the analysis of
acoustic data, in particular, speech recognition
\citep{atal1974,furui1981}.  In the acoustic literature, 
this is referred to as \textit{Cepstral Mean Normalization}
and dates further back at least as far as the work of
John Tukey and colleagues on signals analysis
of time series 
\citep{bogert1963}.\footnote{Note: ``cepstral'' is an
anagram of ``spectral'' accompanied by many more 
whimsical anagrams in that work.}
The goal is the removal of 
``frequency response distortions introduced by 
transmission systems'' \citep{furui1981},
which in our setting removes the idiosyncrasies of 
each individual recording.  This includes the recording equipment, 
audio compression and file formats, and the setting
of recording as the 60 operas contain 48 recorded in 
a studio but with 11 having live or 
partially live recordings as well as one recorded 
for radio.  
Of note, the clustering of the operas 
discussed below only yields
a very weak association 
with the recording type empirically verifying that 
the heterogeneity of the recordings does not 
form the foundation of the cluster analysis.
Much like the work of \cite{kim2006} that 
aims to avoid clustering based on the so-called
``album effect'', our aim in what follows is not 
to learn features specific to the recording equipment
but instead learn features inherent to the operas 
themselves.
Before centring the data, some clip states only appeared
in a single opera whereas after centring the highest proportion
of clip states in a single opera is about 9\%.  Hence,
clip states are shared across the 60 operas rather than 
specific to a single opera recording.

The opera data itself comes unlabeled.  In 
Table~\ref{tab:operaList} of Appendix~\ref{app:notation},
all of the 60 operas are listed with data manually 
copied from each recording.  This includes the 
year of premiere, composer, conductor, performing 
orchestra, and recording type.  For the individual 
pieces, only track names were downloaded of which
1051 had a label embedded in the track name identifying
the piece type.  The remaining 
individual pieces were ``manually'' labeled
by Claude Fable 5.2 as it was beyond our capacity 
to manually human-label all of the pieces.  
This labeling was produced through natural language
processing and internet queries and explicitly not
based on processing the sound data.
100 randomly selected Claude-labeled tracks were checked
by
playing the audio and verifying that it is of the 
correct type.
Ultimately, each piece was assigned one of 
seven manual labels:  
instrumental, recitative, solo, duet, ensemble, 
chorus, and soli $+$ chorus.  These are used
for analysis of the learned piece-states below.

\subsection{Parameter choices, comparison metrics,
and model alternatives}
\label{sec:parameterChoice}

As in most statistical learning methods, there is a 
collection of tuning parameters that must be carefully
chosen.  Our aim is to choose the parameters as 
liberally as possible up to the point where the 
random restarted fits begin to disagree with each
other with respect to Adjusted Rand Index (ARI) 
of the latent state labels.  
That is, too restrictive parameters will fit the same 
uninteresting model every time where most / all of the 
latent states collapse into a single one.  
Too permissive parameters result in random starts
fitting vastly different unrelated models due to the
abundance of local optima. This is the 
stability-based clustering of \cite{BEN2001}
who state that 
``high pairwise similarities indicate a stable clustering pattern.''

In the context of the SSHHMM, after some 
trial-and-error experiments, the following choices were
made in order to achieve some level of stability of our
fitted models over multiple restarts.
The total number of clip 
states was selected to be 
$S=16$, which corresponds to different archetypal 
smoothed wPSD curves.  For variational inference, the
truncation levels of the total number of piece types and 
operas clusters are, respectively, $\bar{P}=6$ and 
$\bar{O}=8$.  Going lower led to less diverse clusters
whereas going higher led to much disagreement across 
restarts.  Nevertheless, for comparison sake, we also
report the results for $\bar{P}=4$.  
The concentration parameter of the transitions,
$\alpha_0$, was set at 10 as going higher led to too many 
of the opera clusters merging into one and going lower
led, once again, to many disagreements across the restarts.
As noted previously, we smoothed the wPSD curves by 
projecting onto $d=20$ coordinates.  We also attempted
the smoother $d=10$, but that resulted in loss of 
information at the clip level and poorer overall 
metrics; that is, the alignment matrix 
as in Figure~\ref{fig:operaClustMat} for $d=20$ 
had less well delineated clusters.
Tempering was implemented on the first 20 passes through
the data identical to what was implemented for the simulated
data.  The threshold for convergence was set to $10^{-8}$.

For the sake of comparing assigned labels across multiple
restarts, different methods, and different parameter choices,
we mainly make use of the ARI, a 
standard method for comparing two labeling that accounts for 
label swapping.  An ARI of 0 means the agreement is no 
better than random chance, and an ARI of 1 is a perfect 
alignment up to label swapping.  
In practice, the total number of unique labels between two sets
does not have to coincide.  However, ARI will penalize 
mergers / splittings of clusters.

As an alternative measure of association, we also consider
the Normalized Mutual Information (NMI).  This is specifically
used for comparing learned piece types to the manual piece labels 
in an attempt to quantify
the association between these two categorizations of the 
pieces that comprise each opera.  For, say, $x$ the 
6 learned piece-types and $y$ the 7 manual labeled types,
the mutual information is 
$$
  \sum_{x,y} p(x,y)\log\left( \frac{p(x,y)}{p(x)p(y)} \right)
$$
where $p(x,y)$ is the empirical proportion of the 2317
pieces that were labeled type $x$ by the SSHHMM and 
type $y$ labeled manually.
The NMI is then just the mutual information normalized by 
the average of the entropies of the two discrete empirical
labeling probabilities. 

As noted in the introduction, we compare our SSHHMM 
with two well-respected models, Latent Dirichlet
Allocation (LDA) and Latent Block Models (LBM),
specifically using the methods outlined in 
\cite{HOFFMAN2010} and \cite{GOVAERT2010},
respectively.  To achieve this, we have to 
construct a matrix that counts the number of 
times a ``word'' (clip) occurs in a 
``document'' (piece or opera).  To construct this
codebook, we take
the same preprocessed wPSD curves projected onto 
$d=20$ coordinates, randomly sample 200,000 clips,
cluster these clips with $k$-means, and then assign
each of the 1,075,921 clips to the closest mean.
In the experiments below, we use both $K=16$ means
to coincide with our $S=16$ hidden clip states 
and the larger $K=100$ for comparison sake
as usual implementations of LDA and LBM work with
larger sparse counts matrices.

In all the experiments to follow, every model was 
fit starting from 20 random seeds.  For the SSHHMM 
models, we chose to identify the ``best'' fitted
model not as the one that achieved the highest 
$\mathcal{L}$ but instead the one that had the 
highest agreement with the other fitted models 
with respect to ARI.  Explicitly, we compute
the mean ARI between a given fit's 
opera clusters and those of each of the other 19 fits.
We also compute this mean ARI at the piece level using
the Viterbi labels. These mean ARIs are again averaged
to get a final agreement score for each of the 20 fits.
Note that clip labels are not included as they typically always
agree with ARI around 0.99.
This is in contrast to the previous section where the 
fit that maximizes $\mathcal{L}$ is kept.  Our reasoning
for this is model misspecification.  In Section~\ref{sec:simulation},
the data was generated from the SSHHMM model whereas 
the empirical results to follow suggest that the 
SSHHMM model (as well as the others considered) is wrong 
for the opera data, but still useful in ascertaining some
structure hidden within this massive corpus of music.

\subsection{Information Gain, Model Stability, and Saturation}

To test the robustness of our SSHHMM with respect
to the full operas dataset and determine if the 
hierarchical Markov structure adds any value to 
this model, we consider fitting the
SSHHMM with tuning parameters as described in 
Section~\ref{sec:parameterChoice}
and checking how likely the fitted models agree over
20 random fits.
However, 
we also consider removing the Markov-aspects 
by setting every row in the transition matrices
to be identical thus forcing the SSHHMM into a 
unordered mixture model setting.  We consider
unordered piece-states, unordered clip-states,
and a model with no order at either level.
We also 
consider the reduced piece model with $\bar{P}=4$.

With respect to information content in the highest ELBO, 
$\mathcal{L}$, values across the 20 model fits,
from all 20 randomly seeded starts, our full 
SSHHMM always achieves the highest $\mathcal{L}$.
At the clip level, using a Markov ordering results in 
a gain of approximately 0.700 nats per clip---i.e. 
753,486 gain / 1,075,921 clips---which implies a 
reduction in uncertainty in predicting the next 
clip state given the previous clip state.
Roughly, this equates to the clip-wise likelihood 
contribution doubling---i.e. $\ee^{0.7}\approx 2$---across 
the 1,075,921 clips even 
after accounting for the increase in parameters.
The information gain for including a Markov ordering
at the piece level is much more subdued at an 
increase of 96 in the ELBO overall.  Nevertheless,
all random seeds resulted in a larger ELBO for the 
full model over the unordered-pieces model, effectively
a sign test with 20 out of 20 successes, indicating
a small but non-zero improvement in the model by 
ordering the pieces.

From a stability / reproducibility standpoint, 
Table~\ref{tab:sshhmmComp} demonstrates that at the clip-level, 
our tuning results in 20 fitted models that almost 
always agree on clip labels up to label-switching.  
For piece labels, the model is slightly more 
self-consistent when the clips are not treated 
as coming from an HMM, but the opera labels 
are more self-consistent when the clips are treated
as an HMM.  
The the full SSHHMM had a slightly lower ARI
than the unordered SSHHMM.  
The identical rows of the unordered model cause 
each cluster to have one distribution over types 
to estimate instead of seven, so the opera level 
is better determined even though the model is poorer.

\begin{table}[]
    \centering
    \begin{tabular}{lc|cccr}
    \hline\hline
    &&\multicolumn{3}{c}{Self ARI} & $\Delta \mathcal{L}$ with \\
    Markov & $\bar{P}$ & opera & piece & clip & 
    full model \\
    \hline 
    both    & 6 & 0.53 & 0.89 & 0.99 & 0 \\
    neither & 6 & 0.44 & 0.94 & 0.99 & 753,612 \\
    clip    & 6 & 0.62 & 0.88 & 0.99 & 96 \\
    piece   & 6 & 0.25 & 0.97 & 0.99 & 753,486 \\
    both    & 4 & 0.72 & 0.94 & 0.99 & 6,154 \\
    \hline\hline
    \end{tabular}
    \caption{A comparison of SSHHMM fit with and without Markov
    chains where the columns opera, piece, and clip refer to the
    median ARI among the 20 random restarts of the model, and
    the final column reports the gap in $\mathcal{L}$ with 
    the full SSHHMM among the best fitted models 
    of each setting.}
    \label{tab:sshhmmComp}
\end{table}

In all of our various settings for fitting the SSHHMM to the 
real opera data, the variational posterior saturates both 
truncation levels.  That is, it always chooses the number of 
opera clusters to be $\bar{O}$ and the number of piece types
to be $\bar{P}$.  This is in stark contrast to the simulated 
data where we saw the correct number of clusters and types 
being chosen even when the truncation level was much higher
than necessary.  Our conjecture is 
that real operas are not well described by a small finite 
number of piece types, which causes the nonparametric prior
to saturate all that it is given.  However, increasing these
truncation levels too high led to spurious unstable fits 
across the 20 restarts.  Hence, we chose modest values for 
$\bar O$ and $\bar P$ to keep the refits stable and 
reproducible.

\subsection{Opera level clustering}

A comparison of 6 different models is detailed in  
Table~\ref{tab:operaFullResults}.
This table was produced by refitting each model 
from 20 random restarts.  We consider our 
full SSHHMM as discussed previously and 
a no-order SSHHMM, which forces the Markov
transition matrices to have identical rows and 
thus replaces the Markov chain with an orderless
mixture model.  Both LDA and LBM are also considered
with both 16 and 100 codewords to which to assign the
clips.  The first row indicates the median ARI of
each method's clustering of the 60 operas over its own 
20 random fits.  Our SSHHMM with full Markov transition 
matrices achieves the highest at 0.53 indicating that it,
empirically speaking, finds the most similar clusterings
of the operas over 20 random restarts.  
The upper and lower quartiles for these self-stability
ARI values are listed in the subsequent 2 rows, and
our ordered SSHHMM's IQR overlaps with LBM's IQR.
All of the methods except the SSHHMM with no order 
chose 8 clusters for the operas.  Our models 
produced the largest cluster that is on average larger than 
those in the LDA or LBM models.  This can, especially 
for the 4-piece-type model of Table~\ref{tab:sshhmmComp}, 
have the effect of boosting the self-consistency ARI values.
That is, the 4-piece-type model resulted in the largest
ARI in Table~\ref{tab:sshhmmComp} at the opera level, 
but also grouped 33 of the 60 operas together into
a single larger cluster.

With respect to the composer 
of the operas, the three models that achieve the 
highest median ARI for clustering operas by their 
composers is our SSHHMM with Markov transitions
along with LDA and LBM both with 100 codewords.  
Albeit, these three methods only achieved median 
ARIs around 0.12 and 0.13.
The final column reports p-values produced via a 
within-composer permutation test to check for association
between the 
recording type, split as a binary variable into 
48 studio recordings and 12 non-studio recordings,
and the fitted opera cluster.  Only 
the full SSHHMM and LDA with $K=100$ resulted in 
anything hinting at a significant association.
Nevertheless, all fitted models had a near-zero ARI 
with respect to recording type, and the p-values from the
other SSHHMMs yielded no discernable significance.  
Hence, these small 
permutation p-values are either very weak evidence of
a recording effect still present in the data or merely
a multiple testing fluke.

\begin{figure}
    \centering
    \includegraphics[width=\linewidth]{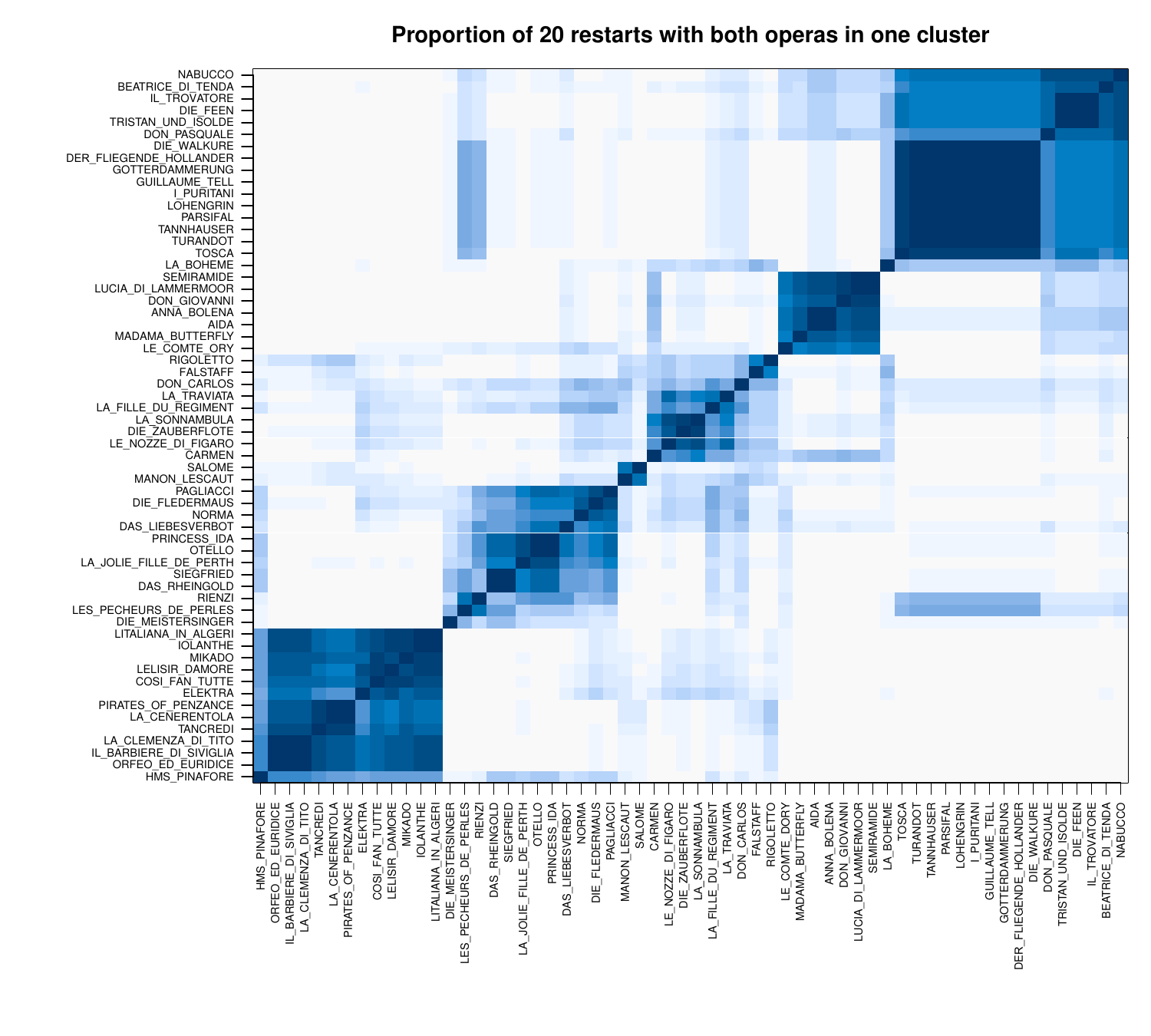}
    \vspace{-0.25in}
    \caption{The consensus matrix between 20 runs of the SSHHMM on 
    the operas dataset.  The darkness of each square indicates
    how often two operas were clustered together.}
    \label{fig:operaClustMat}
\end{figure}

Figure~\ref{fig:operaClustMat} displays the clusters
found from the 20 fits of our full SSHHMM
model as a consensus matrix \citep{MONTI2003}.  
These cells are the proportions out of 20 
fits of which 
any two operas land in the same cluster.
Beyond attempting to associate the composer with the 
opera clusters, the language in 
which the opera is written was also considered.  
The median ARI with the 6 piece-type SSHHMM was only 
0.04.  The 4 piece-type median ARI was a stronger 
0.23, but was a consquence of 25 of the 33 Italian operas
being put into one large cluster with others.
This is also highly
correlated with the composer. 
As a key example, Wagner's very distinct
style produced very differently sounding operas than the 
other German-language composers.

\begin{table}[]
    \centering
    \begin{tabular}{lcccccc}
    \hline\hline
 & SSHHMM & SSHHMM  & LBM  & LBM  & LDA  & LDA \\
 & Markov & no order& $K=16$ & $K=100$ & $K=16$ & $K=100$\\
 \hline
 ARI median & 0.53 &0.44 &0.42 &0.40 &0.29 &0.32 \\
 ARI lower  & 0.40 & 0.34 & 0.37 &0.34 &0.24 &0.27 \\
 ARI upper   & 0.65 & 0.53& 0.49& 0.47& 0.35& 0.38 \\
 Clust Count& 8 & 6 & 8 & 8 & 8 & 8 \\
 Largest Clust & 17 & 25.5 & 12 & 13 & 12 & 12 \\
 Composer ARI & 0.12 & 0.05 &0.08 &0.12 &0.09 &0.13 \\
 Recording pv & 0.02 &  0.58&  0.61 &  0.28&  0.28&  0.01\\
 \hline\hline
    \end{tabular}
    \caption{A comparison of six different models fit to the
    opera data over 20 random fits of each model with median values
    reported.}
    \label{tab:operaFullResults}
\end{table}

\subsection{Piece level clustering}

\begin{figure}
    \centering
    \includegraphics[width=\linewidth]{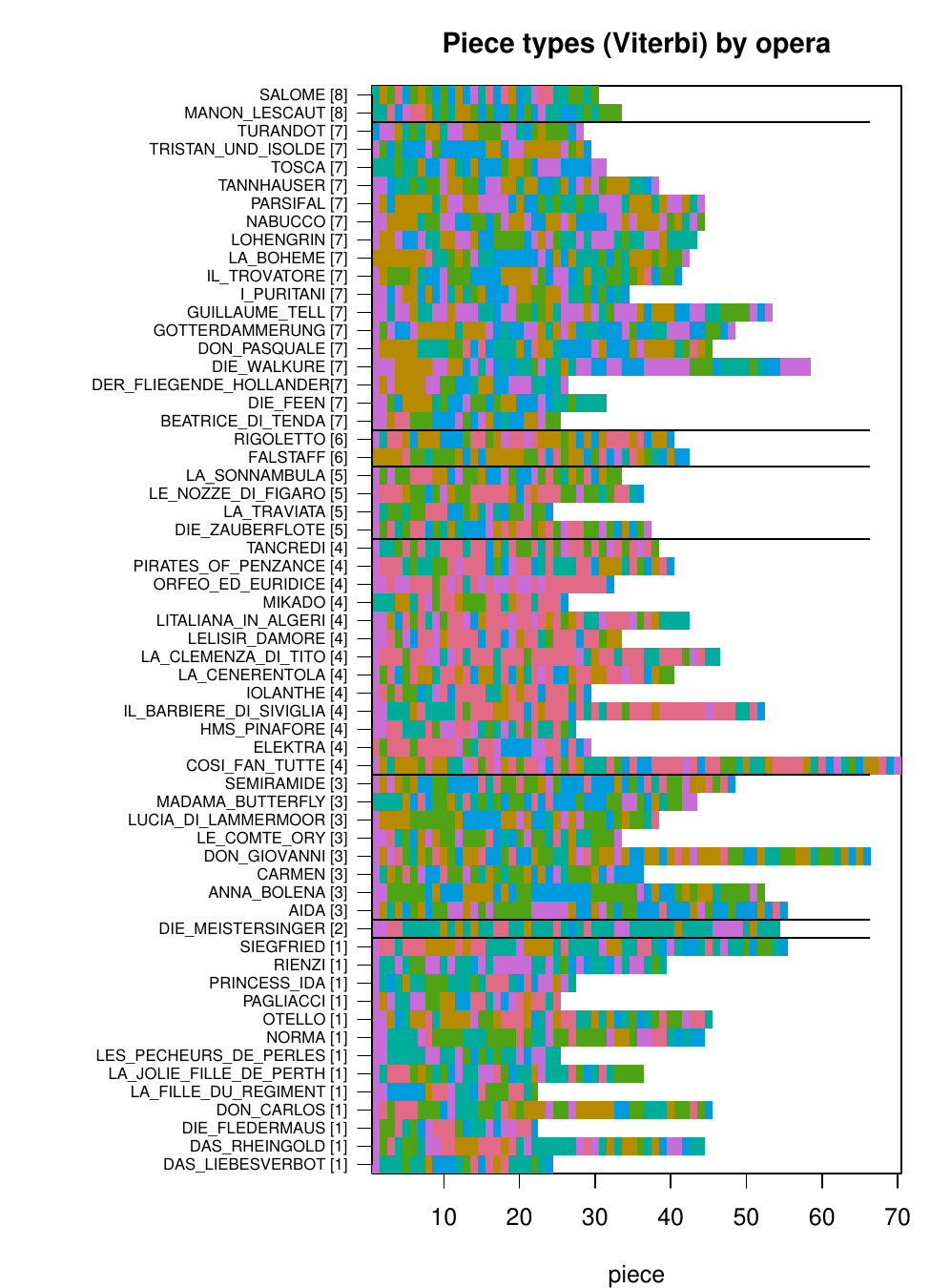}
    \vspace{-0.25in}
    \caption{The Viterbi paths for the piece sequences for each
    of the 60 operas split by fitted cluster.}
    \label{fig:pieceViterbi}
\end{figure}

For each opera, its sequence of pieces is labeled 
via the Viterbi algorithm.  The overall results for the
highest scoring of our 20 fitted models is displayed in 
Figure~\ref{fig:pieceViterbi} where the operas are grouped
by their assigned clusters.  Through visual inspection,
we see that most of the operas begin in the same state.
This is reinforced by the confusion matrix in 
Table~\ref{tab:pieceLabels}.
While our 6-type SSHHMM does not fully agree with the 
7 manual labels for the pieces, there is some notable
structure.  In particular, almost all instrumental-only
pieces occur in state 6, which also contains 67.5\% 
of the chorus pieces.  Meanwhile, 50.4\% of the recitative
pieces, i.e. those where the performers have a dialogue 
delivered with some musicality, fall into state 1.
The competing three models do not delineate these 
piece types as clearly.

\begin{table}[]
    \centering
    \begin{tabular}{l|rrrrrr}
\hline\hline
state         & 1 & 2 & 3 & 4 & 5 & 6 \\
\hline
instrumental  & 1 & 0 & 1 & 1 & 0 & 115 \\
recitative    & 119& 48& 22& 30& 12& 5 \\
solo          & 64& 106& 141& 88& 15& 30 \\
duet          & 86& 82& 100& 104& 135& 24 \\
ensemble      & 73& 85& 63& 82& 82& 20 \\
chorus        & 7& 4& 16& 15& 9& 106 \\
soli + chorus & 34& 60& 57& 85& 119& 71 \\
total         & 384& 385& 400& 405& 372& 371 \\
\hline\hline
    \end{tabular}
    \caption{A confusion matrix comparing the 6 fitted 
    piece types to the 7 manual labeled piece types.}
    \label{tab:pieceLabels}
\end{table}

To compare our model's piece-level performance to others, 
we again consider LDA but now treating each of the 2317
pieces as a separate document to be assigned a mixture of
latent topics.  The results are detailed in 
Table~\ref{tab:piecePerformance}.
The first row implies how stable the model is over 
random restarts with respect to the piece-labels.
Our SSHHMM scored much higher than the LDA models
in this case, and while the unordered SSHHMM is 
more reproducible in this sense,  it suffers with 
worse performance vis à vis capturing recitatives
and agreeing with piece labels.
That is, our full SSHHMM had the strongest
median NMI for assigning learned piece-states to 
manually labeled piece-types.  Of particular note,
our model clusters 50\% of the recitatives together 
and 97\% of the instrumental pieces together, which
is higher than what LDA achieves and indicates
some non-trivial level of musicality captured in the 
learned latent piece-types when Markov ordering is present 
in the model.

\begin{table}[]
    \centering
    \begin{tabular}{l|cccc}
    \hline\hline
      & SSHHMM & SSHHMM & LDA & LDA \\
      & Markov & no order & $K=16$ & $K=100$ \\
      \hline
      ARI Self  &  0.89 & 0.94 & 0.30 & 0.26 \\
      label NMI &  0.140 & 0.101 & 0.067 &  0.071 \\
      recitatives & 50\%  & 23\% & 38\% & 25\% \\
      instrumental& 97\%  & 97\% & 92\% & 81\% \\
      \hline\hline
    \end{tabular}
    \caption{A comparison of SSHHMM and LDA at the piece-level.
      ARI self shows how stable models are across random restarts,
      label NMI is the NMI for the learned piece labels vs
      the manual labels, and recitatives and instrumental show
      the percentage of such pieces that were put into the same
      learned piece type.  The median values over 20 runs are
      reported.
    }
    \label{tab:piecePerformance}
\end{table}

\subsection{Clip level clustering}

The clip level had the overall strongest self-stability over 
sequential runs.  In particular, the full SSHHMM, partially
ordered, and unordered models all agreed with their restarts
at an ARI of 0.99.  In contrast, the k-means codebooks 
only agreed between refitted codebooks at ARIs of 0.87 and 0.41
for $K=16, 100$, respectively.  The median ARI between 
our $S=16$ clip states and the $K=16$ codebook means was
0.59.  Hence, our SSHHMM clip states are not merely 
k-means in disguise. 

\begin{figure}
    \centering
    \includegraphics[width=0.85\linewidth]{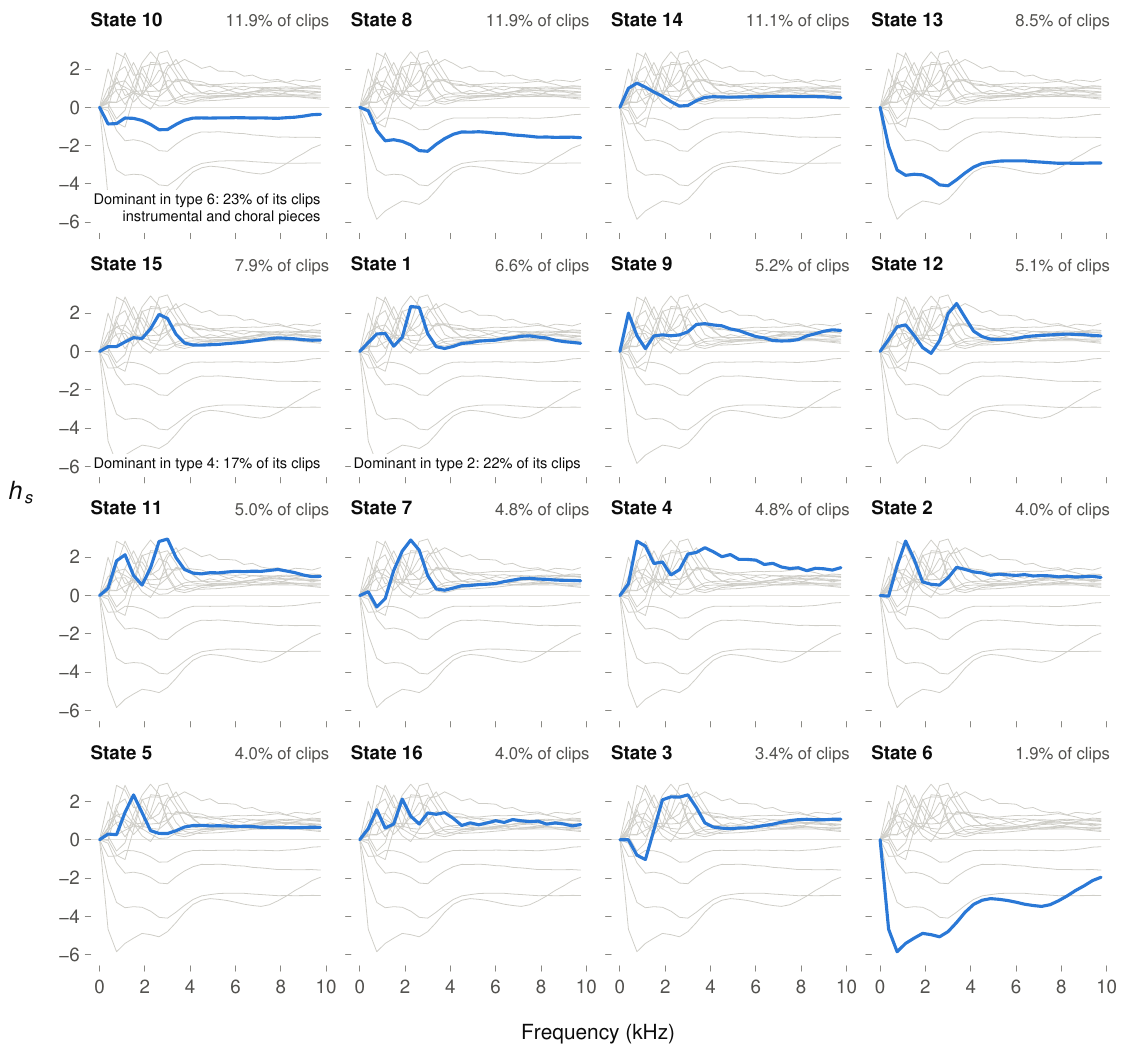}
    \caption{The fitted $S=16$ functional means ($h_s$) 
    for the fitted clip states ordered based on how much of 
    the overall data they capture.}
    \label{fig:clipMeans}
\end{figure}

The functional state means ($h_s$) for 
the $S=16$ states are displayed in Figure~\ref{fig:clipMeans}.
As noted earlier, the tuning of the SSHHMM parameters 
resulted in the most dominant clip state capturing 11.9\%
of the total data and the least dominant capturing 1.9\%.
Experiments were attempted with larger values of $S$, e.g. 
$S=24$, but the reproducibility across random restarts was
hindered and thus are not reported in this work.

\section{Concluding Thoughts}

Overall, the problem of clustering full operas of audio data is 
a challenging task.  Nevertheless, the SSHHMM is seen to provide
reasonable fits.  In particular, for the full model, the 
inclusion of Markov ordering at both the clip and piece level
improved the overall fit with respect to the ELBO.
At the opera level, the SSHHMM had a weak but non-trivial
alignment with the composers and more self-consistent fitting
than LDA or LBM.
The learned latent piece states were able to capture some 
amount of musicality specifically by identifying 
instrumental and recitative pieces with more consistency 
than the other compared methods.
And the SSHHMM was tuned so that learned clip means were
spread across all operas and learned with shared information.
While this model is likely misspecified for the operas themselves,
the simulation experiments show a strong consistency of 
the model fits when the data is generated from the SSHHMM model
as long as the noise is not too high and the sample size
at the opera level is large enough.
Comparisons with LDA, LBM, and k-means demonstrate that the
SSHHMM is not just a glorified variant of these methods 
but a useful approach to mixture modeling at multiple 
levels while crucially sharing information across those 
levels to achieve a superior model fit.

Though, further research can be considered in  
modeling opera data as the truncation levels for 
piece and opera were seen to saturate on the real 
data but not on the simulated data. 
At the lowest model level, we put the THMM of 
\cite{KASHLAK_THMM}, but in future work, this could be 
combined with another HDP to adaptively choose the
number of clip states.
From a data standpoint, our opera
dataset could be augmented to include
multiple different recordings of the same opera to 
further probe the recording and composer effects.
And as noted above, the 375 Hz frequency bins and
half-second clips remove 
pitch and harmony, which could be reconsidered given 
a different preprocessing of the data.

\subsubsection*{Acknowledgments}

The author would like to thank the undergraduate students
Taylor Desilets and Lava Najmdeen at the University
of Alberta for cajoling him into 
running a reading course on Bayesian computation thus forcing
him to better learn the fine details of variational inference.
The author would also like to thank Professor Thomas Hillen
for inviting him to speak on HMMs in jazz music and dance 
at the 2026 Alberta Mathematics Dialogue, which catalyzed 
the formalization of this work.

\subsubsection*{Data Availability}

The complete opera dataset was assembled as part of this 
research.  The post-processed wPSD curves can be found at
\url{https://github.com/cachelack/Musical-Markov-Models.git}
along with accompanying code in R and C for fitting the SSHHMM
to this data.  The raw wav files were not uploaded to GitHub 
as the total file size is 106 GB and as that is likely a 
copyright violation.  If readers are interested in analysis
of this data under different preprocessing techniques, 
e.g. different frequency bin widths or clip length, please contact the
author directly.

\subsubsection*{AI Usage Statement}

This research idea was the sole work of the author 
branching off of past research investigations,
and the dataset was self assembled.  
As noted above, Claude Fable 5.2 was used to assign
manual labels to the unlabeled pieces of music
in the dataset.  The R code to implement 
Algorithm~\ref{alg:vi} was translated and 
optimized into C code 
also with Claude Fable 5.2.  Claude was also used
as a pre-peer review to check for typos and notational
inconsistencies as well as omitted references.
This was especially helpful given the vast number
of equations and notation necessary for 
Section~\ref{sec:SSHHMM}, which were rife with 
typos, indexing issues, and notational clashes. 

%
%

\bibliographystyle{plainnat}
\bibliography{references}

@article{KASHLAK_THMM,
  title = {Topological hidden {M}arkov models},
  author = {Kashlak, Adam B and Loliencar, Prachi and Heo, Giseon},
  journal = {Journal of Machine Learning Research},
  volume = {24},
  number = {340},
  pages = {1--49},
  year = {2023},
}

@article{SMYTH1996,
  title = {Clustering sequences with hidden {M}arkov models},
  author = {Smyth, Padhraic},
  journal = {Advances in neural information processing systems},
  volume = {9},
  year = {1996},
}

@article{COVIELLO2014,
  title = {Clustering hidden {M}arkov models with variational {HEM}},
  author = {Coviello, Emanuele and Chan, Antoni B and Lanckriet, Gert RG},
  journal = {The Journal of Machine Learning Research},
  volume = {15},
  number = {1},
  pages = {697--747},
  year = {2014},
  publisher = {JMLR.org},
}

@article{VASCONCELOS1998,
  title = {Learning mixture hierarchies},
  author = {Vasconcelos, Nuno and Lippman, Andrew},
  journal = {Advances in Neural Information Processing Systems},
  volume = {11},
  year = {1998},
}

@article{COLOMBI2025,
  title = {Hierarchical mixture of finite mixtures},
  author = {Colombi, Alessandro and Argiento, Raffaele and Camerlenghi, Federico and Paci, Lucia},
  journal = {Bayesian Analysis},
  volume = {20},
  number = {4},
  pages = {1231--1259},
  year = {2025},
  publisher = {International Society for Bayesian Analysis},
}

@article{TURNBULL2008,
  title = {Semantic annotation and retrieval of music and sound effects},
  author = {Turnbull, Douglas and Barrington, Luke and Torres, David and Lanckriet, Gert},
  journal = {IEEE Transactions on Audio, Speech, and Language Processing},
  volume = {16},
  number = {2},
  pages = {467--476},
  year = {2008},
  publisher = {IEEE},
}

@article{REN2010,
  title = {Dynamic nonparametric {B}ayesian models for analysis of music},
  author = {Ren, Lu and Dunson, David and Lindroth, Scott and Carin, Lawrence},
  journal = {Journal of the American Statistical Association},
  volume = {105},
  number = {490},
  pages = {458--472},
  year = {2010},
  publisher = {Taylor \& Francis},
}

@article{QI2007,
  author = {Qi, Yuting and Paisley, John William and Carin, Lawrence},
  title = {Music analysis using hidden {M}arkov mixture models},
  journal = {IEEE Transactions on Signal Processing},
  year = {2007},
  volume = {55},
  number = {11},
  pages = {5209--5224},
  publisher = {IEEE},
}

@article{SORIANO2019,
  author = {Jacopo Soriano and Li Ma},
  title = {{Mixture Modeling on Related Samples by $\psi$-Stick Breaking and Kernel Perturbation}},
  volume = {14},
  journal = {Bayesian Analysis},
  number = {1},
  publisher = {International Society for Bayesian Analysis},
  pages = {161 -- 180},
  year = {2019},
  doi = {10.1214/18-BA1106},
  url = {https://doi.org/10.1214/18-BA1106},
}

@article{TEH2004,
  title = {Sharing clusters among related groups: Hierarchical {D}irichlet processes},
  author = {Teh, Yee and Jordan, Michael and Beal, Matthew and Blei, David},
  journal = {Advances in neural information processing systems},
  volume = {17},
  year = {2004},
}

@article{BEAL2001,
  title = {The infinite hidden {M}arkov model},
  author = {Beal, Matthew and Ghahramani, Zoubin and Rasmussen, Carl},
  journal = {Advances in neural information processing systems},
  volume = {14},
  year = {2001},
}

@article{TEH2006,
  author = {Yee W Teh and Michael I Jordan and Matthew J Beal and David M Blei},
  title = {Hierarchical {D}irichlet Processes},
  journal = {Journal of the American Statistical Association},
  volume = {101},
  number = {476},
  pages = {1566--1581},
  year = {2006},
  publisher = {Taylor \& Francis},
  doi = {10.1198/016214506000000302},
}

@inproceedings{WANG2011,
  title = {Online variational inference for the hierarchical {D}irichlet process},
  author = {Wang, Chong and Paisley, John and Blei, David M},
  booktitle = {Proceedings of the fourteenth international conference on artificial intelligence and statistics},
  pages = {752--760},
  year = {2011},
  organization = {JMLR Workshop and Conference Proceedings},
}

@article{SETHURAMAN1994,
  title = {A constructive definition of {D}irichlet priors},
  author = {Sethuraman, Jayaram},
  journal = {Statistica sinica},
  pages = {639--650},
  year = {1994},
  publisher = {JSTOR},
}

@book{BOGACHEV1998,
  title = {Gaussian measures},
  author = {Bogachev, Vladimir I},
  volume = {62},
  year = {1998},
  publisher = {American Mathematical Society Providence},
}

@article{BAUM1966,
  title = {Statistical inference for probabilistic functions of finite state {M}arkov chains},
  author = {Baum, Leonard E and Petrie, Ted},
  journal = {The annals of mathematical statistics},
  volume = {37},
  number = {6},
  pages = {1554--1563},
  year = {1966},
  publisher = {JSTOR},
}

@article{BAUM1970,
  title = {A maximization technique occurring in the statistical analysis of probabilistic functions of {M}arkov chains},
  author = {Baum, Leonard E and Petrie, Ted and Soules, George and Weiss, Norman},
  journal = {The annals of mathematical statistics},
  volume = {41},
  number = {1},
  pages = {164--171},
  year = {1970},
  publisher = {JSTOR},
}

@article{FERGUSON1980,
  title = {Hidden {M}arkov analysis: an introduction},
  author = {Ferguson, JD},
  journal = {Proceedings of the Symposium on the Application of Hidden Markov Models to Text and Speech},
  year = {1980},
  publisher = {Institute for Defense Analysis, Princeton, NJ},
}

@article{RABINER1989,
  title = {A tutorial on {H}idden {M}arkov {M}odels and selected applications in speech recognition},
  author = {Rabiner, Lawrence R},
  journal = {Proceedings of the IEEE},
  volume = {77},
  number = {2},
  pages = {257--286},
  year = {1989},
  publisher = {Ieee},
}

@article{HOFFMAN2013,
  title = {Stochastic variational inference},
  author = {Hoffman, Matthew D and Blei, David M and Wang, Chong and Paisley, John},
  volume = {14},
  pages = {1303–1347},
  journal = {Journal of machine learning research},
  year = {2013},
}

@inproceedings{JOHNSON2014,
  title = {Stochastic variational inference for Bayesian time series models},
  author = {Johnson, Matthew and Willsky, Alan},
  booktitle = {International Conference on Machine Learning},
  pages = {1854--1862},
  year = {2014},
  organization = {PMLR},
}

@phdthesis{BEAL2003,
  title = {Variational algorithms for approximate {B}ayesian inference},
  author = {Beal, Matthew James},
  year = {2003},
  school = {University of London, London},
}

@article{BLEI2006,
  author = {Blei, David M and Jordan, Michael I},
  title = {Variational inference for {D}irichlet process mixtures},
  journal = {Bayesian analysis},
  year = {2006},
  volume = {1},
  number = {1},
  pages = {121--144},
}

@article{ENGEN1975,
  title = {A note on the geometric series as a species frequency model},
  author = {Engen, Steinar},
  journal = {Biometrika},
  volume = {62},
  number = {3},
  pages = {697--699},
  year = {1975},
  publisher = {Oxford University Press},
}

@incollection{EWENS1990,
  title = {Population genetics theory-the past and the future},
  author = {Ewens, Warren John},
  booktitle = {Mathematical and statistical developments of evolutionary theory},
  pages = {177--227},
  year = {1990},
  publisher = {Springer},
}

@article{BLEI2017,
  title = {Variational inference: A review for statisticians},
  author = {Blei, David M and Kucukelbir, Alp and McAuliffe, Jon D},
  journal = {Journal of the American statistical Association},
  volume = {112},
  number = {518},
  pages = {859--877},
  year = {2017},
  publisher = {Taylor \& Francis},
}

@article{BLEI2003,
  title = {Latent {D}irichlet allocation},
  author = {Blei, David M and Ng, Andrew Y and Jordan, Michael I},
  journal = {Journal of machine Learning research},
  volume = {3},
  number = {Jan},
  pages = {993--1022},
  year = {2003},
}

@article{VITERBI1967,
  title = {Error bounds for convolutional codes and an asymptotically optimum decoding algorithm},
  author = {Viterbi, Andrew},
  journal = {IEEE transactions on Information Theory},
  volume = {13},
  number = {2},
  pages = {260--269},
  year = {1967},
  publisher = {IEEE},
}

@article{LEMBER2014,
  author = {Lember, J{\"u}ri and Koloydenko, Alexey A},
  title = {Bridging {V}iterbi and posterior decoding: a generalized risk approach to hidden path inference based on hidden {M}arkov models},
  journal = {The Journal of Machine Learning Research},
  year = {2014},
  volume = {15},
  number = {1},
  pages = {1--58},
  publisher = {JMLR. org},
}

@manual{TUNER,
  title = {{tuneR}: Analysis of Music and Speech},
  author = {Uwe Ligges and Sebastian Krey and Olaf Mersmann and Sarah Schnackenberg},
  year = {2018},
  url = {https://CRAN.R-project.org/package=tuneR},
}

@manual{BSPEC,
  title = {bspec: Bayesian spectral inference},
  author = {Christian Roever},
  year = {2015},
  note = {R package version 1.4},
}

@inproceedings{GRUBER2007,
  title = {Hidden topic {M}arkov models},
  author = {Gruber, Amit and Weiss, Yair and Rosen-Zvi, Michal},
  booktitle = {Artificial intelligence and statistics},
  pages = {163--170},
  year = {2007},
  organization = {PMLR},
}

@article{atal1974,
  author = {Atal, B. S.},
  title = {Effectiveness of linear prediction characteristics of the speech wave for automatic speaker identification and verification},
  journal = {The Journal of the Acoustical Society of America},
  volume = {55},
  pages = {1304--1312},
  year = {1974},
  doi = {10.1121/1.1914702},
}

@article{furui1981,
  author = {Furui, Sadaoki},
  title = {Cepstral analysis technique for automatic speaker verification},
  journal = {IEEE Transactions on Acoustics, Speech, and Signal Processing},
  volume = {29},
  number = {2},
  pages = {254--272},
  year = {1981},
  doi = {10.1109/TASSP.1981.1163530},
}

@incollection{bogert1963,
  author = {Bogert, B. P. and Healy, M. J. R. and Tukey, J. W.},
  title = {The quefrency alanysis of time series for echoes: cepstrum, pseudo-autocovariance, cross-cepstrum and saphe cracking},
  booktitle = {Proceedings of the Symposium on Time Series Analysis},
  editor = {Rosenblatt, M.},
  publisher = {Wiley},
  address = {New York},
  pages = {209--243},
  year = {1963},
}

@inproceedings{logan2000,
  author = {Logan, Beth},
  title = {Mel frequency cepstral coefficients for music modeling},
  booktitle = {Proc. 1st International Symposium on Music Information Retrieval (ISMIR)},
  address = {Plymouth, Massachusetts, USA},
  year = {2000},
}

@inproceedings{kim2006,
  author = {Kim, Youngmoo E. and Williamson, Donald S. and Pilli, Sridhar},
  title = {Towards quantifying the ``album effect'' in artist identification},
  booktitle = {Proc. 7th International Conference on Music Information Retrieval (ISMIR)},
  year = {2006},
}

@inproceedings{mandel2005,
  author = {Mandel, Michael I. and Ellis, Daniel P. W.},
  title = {Song-level features and support vector machines for music classification},
  booktitle = {Proc. 6th International Conference on Music Information Retrieval (ISMIR)},
  pages = {594--599},
  address = {London},
  year = {2005},
}

@article{HOFFMAN2010,
  title = {Online learning for latent dirichlet allocation},
  author = {Hoffman, Matthew and Bach, Francis and Blei, David},
  journal = {advances in neural information processing systems},
  volume = {23},
  year = {2010},
}

@article{GOVAERT2010,
  title = {Latent block model for contingency table},
  author = {Govaert, G{\'e}rard and Nadif, Mohamed},
  journal = {Communications in Statistics—Theory and Methods},
  volume = {39},
  number = {3},
  pages = {416--425},
  year = {2010},
  publisher = {Taylor \& Francis},
}

@article{chipmanBART2010,
  author = {Hugh A. Chipman and Edward I. George and Robert E. McCulloch},
  title = {{BART: Bayesian additive regression trees}},
  volume = {4},
  journal = {The Annals of Applied Statistics},
  number = {1},
  publisher = {Institute of Mathematical Statistics},
  pages = {266 -- 298},
  year = {2010},
  doi = {10.1214/09-AOAS285},
  url = {https://doi.org/10.1214/09-AOAS285},
}

@article{BESAG1991,
  title = {Bayesian image restoration, with two applications in spatial statistics},
  author = {Besag, Julian and York, Jeremy and Molli{\'e}, Annie},
  journal = {Annals of the institute of statistical mathematics},
  volume = {43},
  number = {1},
  pages = {1--20},
  year = {1991},
  publisher = {Springer},
}

@phdthesis{MCCLOSKEY1965,
  author = {McCloskey, John William},
  title = {A model for the distribution of individuals by species in an environment},
  institution = {Michigan State University},
  year = {1965},
}

@article{UEDA1998,
  title = {Deterministic annealing EM algorithm},
  author = {Ueda, Naonori and Nakano, Ryohei},
  journal = {Neural networks},
  volume = {11},
  number = {2},
  pages = {271--282},
  year = {1998},
  publisher = {Elsevier},
}

@inproceedings{KATAHIRA2008,
  title = {Deterministic annealing variant of variational Bayes method},
  author = {Katahira, Kentaro and Watanabe, Kazuho and Okada, Masato},
  booktitle = {Journal of Physics: Conference Series},
  volume = {95},
  number = {1},
  pages = {012015},
  year = {2008},
}

@article{FINE1998,
  title = {The hierarchical hidden Markov model: Analysis and applications},
  author = {Fine, Shai and Singer, Yoram and Tishby, Naftali},
  journal = {Machine learning},
  volume = {32},
  number = {1},
  pages = {41--62},
  year = {1998},
  publisher = {Springer},
}

@article{FOX2011,
  title = {A sticky {HDP-HMM} with application to speaker diarization},
  author = {Fox, Emily B and Sudderth, Erik B and Jordan, Michael I and Willsky, Alan S},
  journal = {The Annals of Applied Statistics},
  pages = {1020--1056},
  year = {2011},
  publisher = {JSTOR},
}

@article{MONTI2003,
  title = {Consensus clustering: a resampling-based method for class discovery and visualization of gene expression microarray data},
  author = {Monti, Stefano and Tamayo, Pablo and Mesirov, Jill and Golub, Todd},
  journal = {Machine learning},
  volume = {52},
  number = {1},
  pages = {91--118},
  year = {2003},
  publisher = {Springer},
}

@incollection{BEN2001,
  title = {A stability based method for discovering structure in clustered data},
  author = {Ben-Hur, Asa and Elisseeff, Andre and Guyon, Isabelle},
  booktitle = {Biocomputing 2002},
  pages = {6--17},
  year = {2002},
  publisher = {World Scientific},
}

@article{RODRIGUEZ2010,
  title = {Latent stick-breaking processes},
  author = {Rodr{\'\i}guez, Abel and Dunson, David B and Gelfand, Alan E},
  journal = {Journal of the American Statistical Association},
  volume = {105},
  number = {490},
  pages = {647--659},
  year = {2010},
  publisher = {Taylor \& Francis},
}

@article{JACQUES2014,
  title = {Functional data clustering: a survey},
  author = {Jacques, Julien and Preda, Cristian},
  journal = {Advances in data analysis and classification},
  volume = {8},
  number = {3},
  pages = {231--255},
  year = {2014},
  publisher = {Springer},
}

@article{HUBERT1985partitions,
  title = {Comparing partitions},
  author = {Hubert, Lawrence and Arabie, Phipps},
  journal = {Journal of classification},
  volume = {2},
  number = {1},
  pages = {193--218},
  year = {1985},
  publisher = {Springer},
}

\appendix

\section{THMM for Dixieland Jazz}
\label{app:dixie}

\begin{figure}[h]
  \centering
  \includegraphics[width=0.85\textwidth]{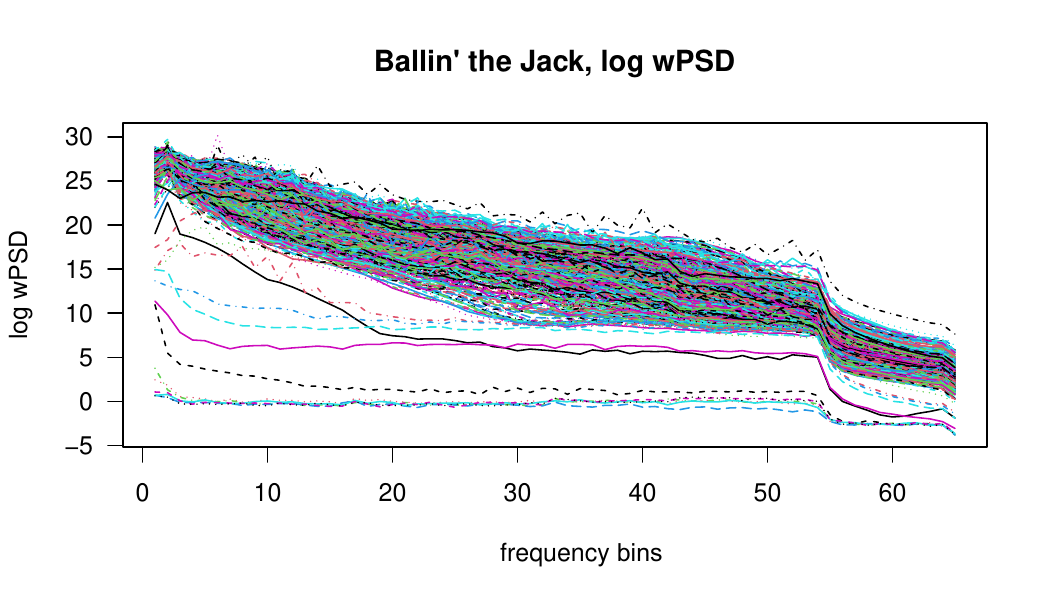}
  \caption{
    \label{fig:ballinPSD}
    A functional data time series of all 
    613 log Welch's Power Spectral Density for the 
    jazz song Ballin' the Jack.
  }
\end{figure}

\begin{figure}[h]
  \centering
  \includegraphics[width=0.85\textwidth]{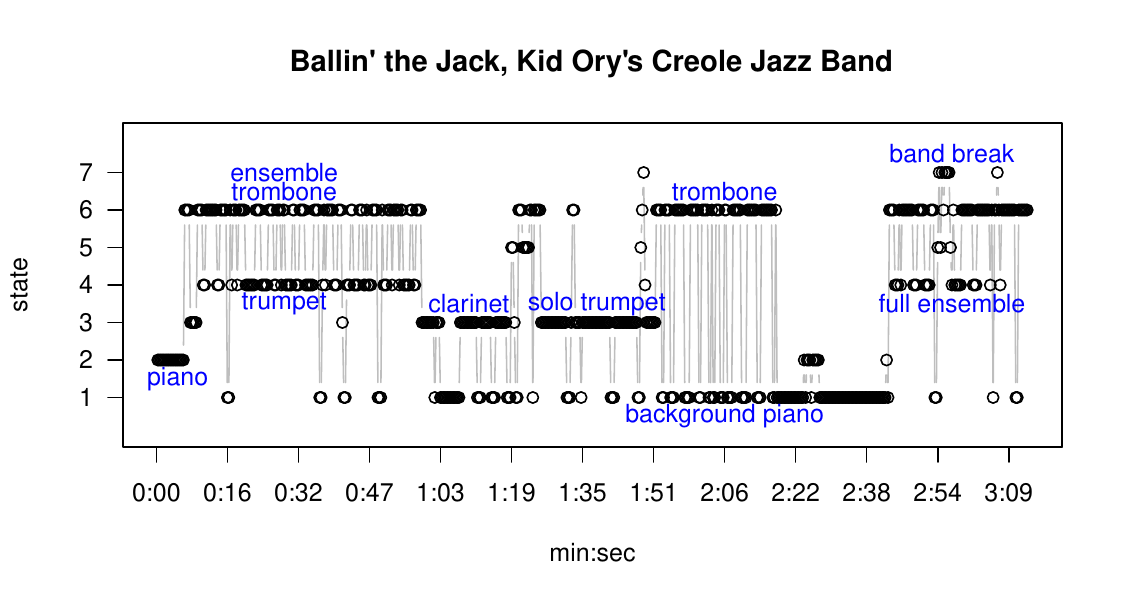}
  \caption{
    \label{fig:ballinStates}
    The Viterbi path from a fitted 7-state THMM
    to the jazz song Ballin' the Jack with post-hoc
    state labels based on the dominant instruments.
  }
\end{figure}

The motivation for this work on opera clustering emanated
from the amusing 
application of the methodology from \cite{KASHLAK_THMM}
for clustering hidden sleep states from EEG data to
clustering hidden music states in Dixieland jazz 
orchestrations.  In this appendix, we reproduce the 
THMM model fitted to Kid Ory's Creole Jazz Band's 
version of ``Ballin' the Jack'' from 1945.  This
song originates as a ragtime / jazz dance
piece from 1913 and is featured in  
the 1942 movie ``For Me and My Gal'' as a dance number
performed by Gene Kelly and Judy Garland.
The frontline of Kid Ory's band was the trombone 
played by Ory himself,
the trumpet, and the clarinet.
For rhythm and percussion, the piano, drums, 
guitar and bass are present.

The wav file for Ballin' the Jack was first processed
via the \texttt{tuneR} package in R \citep{TUNER}.
The sampling rate is 48 kHz and the song was split into clips
of length $60/190\approx0.316$ seconds for a beat-synchronous 190 bpm,
which is 
15158 samples per clip and a total of
$T=613$ clips.
Each clip is transformed into its Welch's 
log power spectral density via the \texttt{bspec}
package \citep{BSPEC} keeping the first 64 frequency bins.
The complete dataset of 613 log wPSDs is displayed 
in Figure~\ref{fig:ballinPSD}.  These were not centred
unlike the opera data as only a single recording is considered.

The THMM is fitted via the \texttt{funHMM} package, 
which implements the algorithms in \cite{KASHLAK_THMM}
and others.  The Viterbi path along with post-hoc
state labels is displayed in Figure~\ref{fig:ballinStates}.
The song begins with about 6 seconds of solo jazz piano
(state 2) before moving into an ensemble with the 
dominant instruments being the trombone (state 6)
and trumpet (state 4) but with others still noticeable.
This lasts until 58 seconds where the solo clarinet (state 3) 
takes the lead with the background piano and percussion  (state 1)
still in play.  The trombone (states 5/6) hits at 1:24 
followed quickly by a solo trumpet playing in a higher register 
than earlier and confounding the clarinet's state 3.
The trombone (state 6) and background piano/percussion (state 1)
take over at 1:50.  The song quiets a bit at 2:18 where only
piano and percussion are present.  Then, for the finale, 
the full band returns strongly at 2:42 once again dominated
by the trombone (state 6) and ensemble trumpet (state 4)
until the end of the song with a powerful 8-count band break (state 7)
coming in at 2:53 where the brass play the same notes
in unison with the accompaniment taking a rest.
A video of this state sequence with accompanying audio 
can be found at 
\url{https://sites.ualberta.ca/~kashlak#ballinTHMM}
for those readers who wish to hear the Markov state
transitions themselves.

\section{Long Tables}
\label{app:notation}

This appendix contains two tables.
Table~\ref{tab:notation} detailing
each of the symbols and notation used throughout this
work to assist the reader (and author) in keeping 
everything organized.
Table~\ref{tab:operaList} is a listing of the 
60 operas that make up the dataset 
along with their composer, year of first performance,
conductor, and orchestra along with a flag indicating
if the recording is from a studio, live performance, 
composite of the two, or radio broadcast.

{\small
\renewcommand{\arraystretch}{1.15}
\begin{longtable}{@{}p{0.23\textwidth}p{0.73\textwidth}@{}}
\caption{Symbols used in Section~\ref{sec:dataModel} and
Section~\ref{sec:modelFit}, in order of appearance within each group.}
\label{tab:notation}\\
\toprule
Symbol & Description \\
\midrule
\endfirsthead
\multicolumn{2}{@{}l}{\emph{Table~\ref{tab:notation}, continued}}\\
\toprule
Symbol & Description \\
\midrule
\endhead
\midrule
\multicolumn{2}{r@{}}{\emph{continued on the next page}}\\
\endfoot
\bottomrule
\endlastfoot
 
\multicolumn{2}{@{}l}{\textbf{Data and indices}}\\
$M$; $m$ & number of operas; index of an opera \\
$N_m$; $n$ & number of pieces in opera $m$; index of a piece \\
$T_{m,n}$; $t$ & number of clips in piece $n$ of opera $m$; index of a clip \\
$T_{\mathrm{tot}}$ & total number of clips, $\sum_{m,n}T_{m,n}$ \\ 
$X_m$ & opera $m$, the sequence of its pieces \\
$X_{m,n}$ & piece $n$ of opera $m$, a functional time series of clips \\
$X_{m,n,t}$ & clip $t$ of piece $(m,n)$, a log power spectral density \\
$\tau$ & argument of a clip, frequency rescaled to $[0,1]$ \\
$x$, $x_t$ & a generic clip; clip $t$ of a generic piece \\
$\mathcal{X}$ & separable Banach space of functions on $[0,1]$ containing the clips \\[4pt]
 
\multicolumn{2}{@{}l}{\textbf{Latent variables}}\\
$\mathcal{S}_{m,n,t}$; $S$ & clip state of clip $(m,n,t)$; number of clip states \\
$\mathcal{P}_{m,n}$ & piece type of piece $(m,n)$, with $\mathcal{P}_{m,0}=0$ the start state \\
$\mathcal{O}_m$ & opera cluster of opera $m$ \\
$s,s'$; $p,p',k$; $o,o'$ & generic clip states; piece types ($k$ the previous type); opera clusters \\[4pt]
 
\multicolumn{2}{@{}l}{\textbf{Clip level: emissions}}\\
$\mu$ & centred Gaussian measure on $\mathcal{X}$, the law of the noise \\
$\mathcal{H}_\mu$, $\|\cdot\|_{\mathcal{H}_\mu}$, $\langle\cdot,\cdot\rangle_{\mathcal{H}_\mu}$
  & Cameron--Martin space of $\mu$, its norm and its inner product \\
$R_\mu$ & covariance operator of $\mu$ \\
$\mathcal{X}^*$, $\mathcal{X}^*_\mu$ & dual space of $\mathcal{X}$; its closure in $L^2(\mu)$ \\
$h_s$ & mean shift of clip state $s$, an element of $\mathcal{H}_\mu$ \\
$\widehat{h}_s$ & Paley--Wiener integral of $h_s$ \\
$\mu_s$ & emission measure of clip state $s$, $\mu(\,\cdot\,-h_s)$ \\
$\ell_s$ & Cameron--Martin density $d\mu_s/d\mu$ \\
$b_s$ & emission function of the THMM, from the Onsager--Machlup functional \\
$\varepsilon$; $\mu^{\varepsilon}$ & noise scale; law of $\varepsilon W$ for $W\sim\mu$ \\ 
$e_i$; $\widehat{e}_i$ & orthonormal basis of $\mathcal{H}_\mu$; the corresponding linear functionals \\ 
$d$ & dimension of the projected model \\ 
$Y_{m,n,t}$ & first $d$ coordinates of clip $(m,n,t)$, a vector in $\mathbb{R}^d$ \\ 
$X^{(d)}_{m,n,t}$ & projection of clip $(m,n,t)$ onto the span of $e_1,\ldots,e_d$ \\ 
$\theta_s$ & coordinates of $h_s$, a vector in $\mathbb{R}^d$ \\ 
$g_s$ & Gaussian emission density of clip state $s$ in the projected model \\[4pt] 
 
\multicolumn{2}{@{}l}{\textbf{Clip level: a THMM for each piece type}}\\
$\sigma_p$ & initial distribution over clip states for piece type $p$ \\
$B_p$ & transition matrix between clip states for piece type $p$ \\
$\phi_p$ & THMM parameters of piece type $p$, $(\sigma_p,B_p)$ \\
$\Phi$; $\Delta^{S-1}$ & parameter space of $\phi_p$; probability simplex in $\mathbb{R}^S$ \\
$f(\,\cdot\,|\,\phi_p)$ & density of a whole piece of type $p$ \\
$\lambda_0$; $\lambda_s$ & Dirichlet parameter of the prior on $\sigma_p$; on row $s$ of $B_p$ \\
$H$ & base measure, the prior distribution of $\phi_p$ on $\Phi$ \\[4pt]
 
\multicolumn{2}{@{}l}{\textbf{Piece level: an HDP-HMM over piece types}}\\
$G_0$ & global random measure on $\Phi$, with atoms $\phi_p$ and weights $\beta_p$ \\
$\gamma$ & concentration parameter of $G_0$ \\
$\beta$; $\beta'_p$ & global weights of the piece types; their stick-breaking fractions \\
$G_o^{(k)}$ & transition measure out of piece type $k$ in opera cluster $o$ \\
$\alpha_0$ & concentration parameter of the transition measures \\
$\pi_o^{(k)}$; $\pi_{o,p}^{(k)}$ & transition probabilities out of type $k$ in cluster $o$; the entry for type $p$ \\
$\pi_o^{(0)}$ & distribution of the first piece type in cluster $o$ \\
$\pi_{o,p}^{(k)\prime}$ & stick-breaking fractions of $\pi_o^{(k)}$ given $\beta$ \\
$A^{(o)}$ & transition matrix between piece types in cluster $o$, with rows $\pi_o^{(k)}$ \\
$\tilde\pi_o^{(k)}$, $c_{o,j}^{(k)}$ (Remark~2.2) & local stick weights and atom labels in Sethuraman's representation \\[4pt]
 
\multicolumn{2}{@{}l}{\textbf{Opera level: a mixture over transition laws}}\\
$\omega$; $\omega'_o$ & weights of the opera clusters; their stick-breaking fractions \\
$\eta$ & concentration parameter of $\omega$ \\[4pt]
 
\multicolumn{2}{@{}l}{\textbf{Distributions and functions}}\\
$\mathrm{DP}(\alpha,G)$ & Dirichlet process with concentration $\alpha$ and base measure $G$ \\
$\mathrm{GEM}(\gamma)$ & stick-breaking distribution with $\mathrm{Beta}(1,\gamma)$ fractions \\
$\mathrm{Dir}$, $\mathrm{Beta}$, $\mathcal{N}$ & Dirichlet, beta and Gaussian distributions \\
$\delta_\phi$ & point mass at $\phi$ \\
$\Gamma$; $\psi$ & gamma function; digamma function $\Gamma'/\Gamma$ \\
$\mathrm{KL}(\cdot\,\|\,\cdot)$ & Kullback--Leibler divergence \\
$\mathbbm{1}\{\cdot\}$ & indicator function \\[4pt]
 
\multicolumn{2}{@{}l}{\textbf{Variational family}}\\
$\Theta_G$ & global variables $(\beta,\omega,\pi,\phi,h,\varepsilon)$ \\
$\Theta_{L,m}$ & local variables $(\mathcal{O}_m,\mathcal{P}_{m,\cdot},\mathcal{S}_{m,\cdot,\cdot})$ of an opera \\
$q$ & variational distribution \\
$\bar{P}$; $\bar{O}$ & truncation level for the piece types; for the opera clusters \\
$\beta_{\bar{P}+1}$ & total weight of the piece types beyond the truncation \\
$a_o$, $b_o$ & beta parameters of $q(\omega'_o)$ \\
$\nu_{o,k}$ & Dirichlet parameter of $q(\pi_o^{(k)})$, a vector of length $\bar{P}+1$ \\
$\zeta_{p,0}$; $\zeta_{p,s}$ & Dirichlet parameter of $q(\sigma_p)$; of $q(B_p(s,\cdot))$ \\
$\nu_{o,k,\cdot}$, $\zeta_{p,s,\cdot}$ & sums of the entries of $\nu_{o,k}$ and of $\zeta_{p,s}$ \\[4pt]
 
\multicolumn{2}{@{}l}{\textbf{Local update}}\\
$\tilde\omega_o$, $\tilde\pi_o^{(k)}$, $\tilde\sigma_p$, $\tilde B_p$
  & exponentiated expected logarithms of $\omega_o$, $\pi_o^{(k)}$, $\sigma_p$ and $B_p$ \\
$u_t$, $v_t$ & clip-level forward and backward variables \\
$Z_{m,n}(p)$ & evidence for piece $(m,n)$ being of type $p$ \\
$r_{m,n,t}(s\,|\,p)$ & probability of clip state $s$ at clip $t$, given piece type $p$ \\
$\xi_{m,n,t}(s,s'\,|\,p)$ & probability of the transition $s\to s'$ into clip $t$, given piece type $p$ \\
$U_n$, $V_n$ & piece-level forward and backward variables \\
$Z_m(o)$ & evidence for opera $m$ belonging to cluster $o$ \\
$\rho_{m,n}(p\,|\,o)$ & probability of piece type $p$ at piece $n$, given cluster $o$ \\
$\chi_{m,n}(k,p\,|\,o)$ & probability of the transition $k\to p$ into piece $n$, given cluster $o$ \\
$\kappa_m(o)$ & probability that opera $m$ belongs to cluster $o$ \\
$w_{m,n}(p)$ & marginal probability that piece $(m,n)$ is of type $p$ \\[4pt]
 
\multicolumn{2}{@{}l}{\textbf{Global update and objective}}\\
$M_o$ & expected number of operas in cluster $o$ \\
$c_{m,n,t}(s)$ & marginal probability that clip $(m,n,t)$ is in state $s$ \\
$J(\beta)$ & part of the objective function that depends on $\beta$ \\
$E_p$ & sum of $\log\tilde\pi_o^{(k)}(p)$ over clusters $o$ and previous types $k$ \\
$y_p$ & unconstrained parameters of $\beta$, with $\beta_p\propto e^{y_p}$ \\
$\mathcal{L}$ & evidence lower bound, the objective function \\
$\iota$ (Remark~\ref{rmk:practical}) & tempering parameter for the clip-level evidence \\
 
\end{longtable}
}

{\small
\begin{longtable}{@{}>{\raggedright\arraybackslash}p{0.190\textwidth}c>{\raggedright\arraybackslash}p{0.128\textwidth}>{\raggedright\arraybackslash}p{0.207\textwidth}>{\raggedright\arraybackslash}p{0.232\textwidth}c@{}}
\caption{The $M=60$ operas analysed in Section~\ref{sec:musicClust}, grouped
by composer.  The year is that of the premiere performance.  The final column
records the provenance of the recording analysed: S, studio session;
L, live performance; LC, live composite edited from two or more
performances; R, radio studio production made for broadcast.}
\label{tab:operaList}\\
\toprule
Opera & Year & Composer & Conductor & Orchestra & Rec. \\
\midrule
\endfirsthead
\multicolumn{6}{@{}l}{\emph{Table~\ref{tab:operaList}, continued}}\\
\toprule
Opera & Year & Composer & Conductor & Orchestra & Rec. \\
\midrule
\endhead
\midrule
\multicolumn{6}{r@{}}{\emph{continued on the next page}}\\
\endfoot
\bottomrule
\endlastfoot
 
Orfeo ed Euridice & 1762 & Gluck & Diego Fasolis & I Barocchisti & S \\
\addlinespace[4pt]
Le nozze di Figaro & 1786 & Mozart & Ren\'e Jacobs & Concerto K\"oln & S \\
Don Giovanni & 1787 &  & Herbert von Karajan & Berliner Philharmoniker & S \\
Cos\`i fan tutte & 1790 &  & Herbert von Karajan & Philharmonia Orchestra & S \\
Die Zauberfl\"ote & 1791 &  & Sir Georg Solti & Wiener Philharmoniker & S \\
La clemenza di Tito & 1791 &  & Ren\'e Jacobs & Freiburger Barockorchester & S \\
\addlinespace[4pt]
L'italiana in Algeri & 1813 & Rossini & Carlo Maria Giulini & Orchestra del Teatro alla Scala & S \\
Tancredi & 1813 &  & Roberto Abbado & M\"unchner Rundfunkorchester & S \\
Il barbiere di Siviglia & 1816 &  & Will Humburg & Budapest Failoni Chamber Orchestra & S \\
La Cenerentola & 1817 &  & Riccardo Chailly & Orchestra del Teatro Comunale di Bologna & S \\
Semiramide & 1823 &  & Antonino Fogliani & Virtuosi Brunensis & LC \\
Le comte Ory & 1828 &  & Jes\'us L\'opez-Cobos & Orchestra del Teatro Comunale di Bologna & LC \\
Guillaume Tell & 1829 &  & Riccardo Muti & Orchestra del Teatro alla Scala & L \\
\addlinespace[4pt]
Anna Bolena & 1830 & Donizetti & Julius Rudel & London Symphony Orchestra & S \\
L'elisir d'amore & 1832 &  & James Levine & Metropolitan Opera Orchestra & S \\
Lucia di Lammermoor & 1835 &  & Georges Pr\^etre & RCA Italiana Opera Orchestra & S \\
La fille du r\'egiment & 1840 &  & Richard Bonynge & Orchestra of the Royal Opera House & S \\
Don Pasquale & 1843 &  & Riccardo Muti & Philharmonia Orchestra & S \\
\addlinespace[4pt]
La sonnambula & 1831 & Bellini & Richard Bonynge & National Philharmonic Orchestra & S \\
Norma & 1831 &  & Riccardo Muti & Orchestra del Maggio Musicale Fiorentino & L \\
Beatrice di Tenda & 1833 &  & Richard Bonynge & London Symphony Orchestra & S \\
I puritani & 1835 &  & Julius Rudel & London Philharmonic Orchestra & S \\
\addlinespace[4pt]
Die Feen & 1834 & Wagner & G\'abor \"Otv\"os & Cagliari Theatre Orchestra & LC \\
Das Liebesverbot & 1836 &  & Wolfgang Sawallisch & Bayerisches Staatsorchester & L \\
Rienzi & 1842 &  & Heinrich Hollreiser & Staatskapelle Dresden & S \\
Der fliegende Holl\"ander & 1843 &  & Sir Georg Solti & Chicago Symphony Orchestra & S \\
Tannh\"auser & 1845 &  & Giuseppe Sinopoli & Philharmonia Orchestra & S \\
Lohengrin & 1850 &  & Semyon Bychkov & Cologne West German Radio Orchestra & S \\
Tristan und Isolde & 1865 &  & Christian Thielemann & Orchester der Wiener Staatsoper & L \\
Die Meistersinger von N\"urnberg & 1868 &  & Herbert von Karajan & Staatskapelle Dresden & S \\
Das Rheingold & 1869 &  & Herbert von Karajan & Berliner Philharmoniker & S \\
Die Walk\"ure & 1870 &  & Herbert von Karajan & Metropolitan Opera Orchestra & L \\
Siegfried & 1876 &  & Joseph Keilberth & Bayreuther Festspielorchester & L \\
G\"otterd\"ammerung & 1876 &  & Herbert von Karajan & Berliner Philharmoniker & S \\
Parsifal & 1882 &  & James Levine & Metropolitan Opera Orchestra & S \\
\addlinespace[4pt]
Nabucco & 1842 & Verdi & Giuseppe Sinopoli & Deutsche Oper Berlin & S \\
Rigoletto & 1851 &  & James Levine & Metropolitan Opera Orchestra & S \\
Il trovatore & 1853 &  & Zubin Mehta & New Philharmonia Orchestra & S \\
La traviata & 1853 &  & Richard Bonynge & National Philharmonic Orchestra & S \\
Don Carlos & 1867 &  & Sir Georg Solti & Orchestra of the Royal Opera House & S \\
Aida & 1871 &  & Riccardo Muti & New Philharmonia Orchestra & S \\
Otello & 1887 &  & Sir Georg Solti & Chicago Symphony Orchestra & LC \\
Falstaff & 1893 &  & Herbert von Karajan & Wiener Philharmoniker & S \\
\addlinespace[4pt]
Les p\^echeurs de perles & 1863 & Bizet & Michel Plasson & Orchestre du Capitole de Toulouse & S \\
La jolie fille de Perth & 1867 &  & Georges Pr\^etre & Nouvel Orchestre Philharmonique de Radio France & S \\
Carmen & 1875 &  & Sir Georg Solti & London Philharmonic Orchestra & S \\
\addlinespace[4pt]
Die Fledermaus & 1874 & J.\ Strauss II & Friedrich Haider & Cologne West German Radio Orchestra & R \\
\addlinespace[4pt]
H.M.S.\ Pinafore & 1878 & Sullivan & Sir Charles Mackerras & Welsh National Opera Orchestra & S \\
The Pirates of Penzance & 1879 &  & Isidore Godfrey & Royal Philharmonic Orchestra & S \\
Iolanthe & 1882 &  & Royston Nash & Royal Philharmonic Orchestra & S \\
Princess Ida & 1884 &  & Sir Malcolm Sargent & Royal Philharmonic Orchestra & S \\
The Mikado & 1885 &  & Sir Charles Mackerras & Welsh National Opera Orchestra & S \\
\addlinespace[4pt]
Pagliacci & 1892 & Leoncavallo & Riccardo Muti & The Philadelphia Orchestra & LC \\
\addlinespace[4pt]
Manon Lescaut & 1893 & Puccini & James Levine & Metropolitan Opera Orchestra & S \\
La boh\`eme & 1896 &  & James Levine & National Philharmonic Orchestra & S \\
Tosca & 1900 &  & Herbert von Karajan & Berliner Philharmoniker & S \\
Madama Butterfly & 1904 &  & Sir John Barbirolli & Orchestra del Teatro dell'Opera di Roma & S \\
Turandot & 1926 &  & Zubin Mehta & London Philharmonic Orchestra & S \\
\addlinespace[4pt]
Salome & 1905 & R.\ Strauss & Seiji Ozawa & Staatskapelle Dresden & S \\
Elektra & 1909 &  & Sir Georg Solti & Wiener Philharmoniker & S \\
 
\end{longtable}
}

\end{document}